\documentclass[aps,pra,11pt,onecolumn,tightenlines,superscriptaddress,notitlepage,bibnotes,longbibliography]{revtex4-1}
\usepackage[OT1]{fontenc}

\usepackage{amsmath,amssymb,amsthm,mathrsfs,microtype,xcolor,graphicx}
\usepackage{etoolbox}
\usepackage{tikz}
\usetikzlibrary{decorations.pathreplacing}
\DeclareMathSizes{8.6}{8.6}{6}{5}
\makeatletter
\patchcmd{\@bibdataout@aps}{author="00"}{author="48"}{}%
{\PackageWarning{revtex4-1}{Using the default bibliography name format}}
\makeatother
\graphicspath{{channel-figure/}{cyclic-figure/}}
\usepackage[colorlinks=true,citecolor=blue,urlcolor=blue,
linkcolor=blue,bookmarksnumbered=true]{hyperref}
\newcommand{\notetitle}{The cost of independence in quantum state preparation and channel simulation}
\hypersetup{pdftitle={\notetitle},pdfauthor={}}
\DeclareMathOperator{\Tr}{Tr}
\DeclareMathOperator{\supp}{supp}
\newcommand{\EC}{E_{\mathrm C}}
\newcommand{\EF}{E_{\mathrm F}}
\newcommand{\Esc}{\mathscr{E}}
\newcommand{\Erel}{\mathscr{E}^{\mathrm{rel}}}
\newcommand{\Sh}{\mathcal S}

\theoremstyle{definition}
\newtheorem{theorem}{Theorem}
\newtheorem{lemma}[theorem]{Lemma}
\newtheorem{corollary}[theorem]{Corollary}
\let\oldaddcontentsline\addcontentsline
\newcommand{\excludetoc}{\renewcommand{\addcontentsline}[3]{}}
\newcommand{\includetoc}{\let\addcontentsline\oldaddcontentsline}

\begin{document}
	\title{\notetitle}
	\author{Ludovico Lami}
	\affiliation{Scuola Normale Superiore, Piazza dei Cavalieri 7, 56126 Pisa, Italy}
	\author{Yinan Li}
	\affiliation{School of Artificial Intelligence, Hubei Center for Applied Mathematics,
		and Hubei Key Laboratory of Computational Science, Wuhan University, Wuhan 430072, China}
	\author{Bartosz Regula}
	\affiliation{Mathematical Quantum Information RIKEN Hakubi Research Team,
		RIKEN Pioneering Research Institute (PRI) and RIKEN Center for Quantum Computing (RQC),
		Wako, Saitama 351-0198, Japan}
	\author{Xin Wang}
	\affiliation{The Hong Kong University of Science and Technology (Guangzhou),
		Guangdong 511453, China}
	\author{Chengkai Zhu}
	\email{zhuchengkai7@gmail.com}
	\affiliation{QudeLeap Research, Shanghai 200030, China}
	
	\begin{abstract}
		We show that, among all multipartite states with given bipartite marginals, the product of those marginals minimizes the entanglement cost. We establish an analogous result for the parallel simulation of quantum channels with prescribed marginal channels. This implies that correlations cannot lower the entanglement cost; however, we show that they can affect the rate at which the optimal fidelity of entanglement dilution decays when the supply of entanglement falls below this cost. Specifically, we prove that correlations among $k$ pairs can reduce the strong converse exponent by a factor of at most $k$, and that this bound is tight. As applications, we characterize the parallel entanglement cost of a quantum channel as the asymptotic quantum communication rate per port guaranteed when only the common marginal channel is known, and the receiver has access to a complete environment measurement record. We further derive expressions for the classical and potential classical capacities of quantum channels in terms of entanglement cost and conditional entanglement cost, respectively.
	\end{abstract}
	\maketitle
	
	\begingroup
	\small
	\tableofcontents
	\endgroup
	
	\section{Introduction}\label{sec:intro}
	
	The two cornerstones of the theory of entanglement manipulation are the tasks of entanglement distillation and entanglement dilution~\cite{BBPS,BDSW,HorodeckiReview}, which consist, respectively, in obtaining pure ebits from noisy mixed states and in expanding pure ebits to prepare mixed states. In this paper, we will be concerned with the latter task: the ultimate achievable rate in entanglement dilution, called the entanglement cost, is a key entanglement measure\,---\,and in fact, in a precise asymptotic sense, the largest possible entanglement measure~\cite{HHHBounds,DHR,Winter}. It can be expressed as the regularization of the entanglement of formation~\cite{HHT, YKHL}, but this asymptotic characterization, which involves optimizing the entropy of entanglement over arbitrary decompositions of many copies of the state, is prohibitively difficult numerically, as the underlying Hilbert space dimension grows exponentially with the number of copies, and analytically intractable, as no general mechanism to control the speed of convergence is known to apply in general.
	
	This makes the study of the properties of the entanglement cost particularly challenging. A particularly desirable property of entanglement measures is strong superadditivity, which, intuitively, expresses the fact that, given a four-partite state $\rho_{A_1B_1A_2B_2}$, the total entanglement as calculated with respect to the bipartition $A_1A_2:B_1B_2$ is larger than the sums of the entanglement in $A_1:B_1$ and that in $A_2:B_2$, due to erasure of the cross-entanglement between $A_i$ and $B_j$ ($i\neq j$) that happens upon taking the marginals: formally, $E(\rho_{A_1B_1A_2B_2}) \geq E(\rho_{A_1B_1}) + E(\rho_{A_2B_2})$. Many entanglement measures turn out to be strongly superadditive, such as the distillable entanglement~\cite{MSW} and the squashed entanglement~\cite{Tucci1999,squashed}. However, superadditivity has been recently claimed to fail, already for product states $\rho_{A_1B_1A_2B_2} = \rho_{A_1B_1}\otimes \rho_{A_2B_2}$, for the entanglement cost~\cite{WangEntanglementCost}. Intuitively, this means that preparing two states can be cheaper, in terms of entanglement consumption, than the sum of the two costs.
	
	And yet, the intuition is that the product of the marginals $\rho_{A_1B_1}\otimes \rho_{A_2B_2}$ should contain less entanglement than the global, correlated state $\rho_{A_1B_1A_2B_2}$. How can we reconcile this intuition with the failure of strong superadditivity for the entanglement cost? The idea is that, rather than comparing the entanglement cost of $\rho_{A_1B_1A_2B_2}$ with the \emph{sum} of the entanglement costs of $\rho_{A_1B_1}$ and $\rho_{A_2B_2}$, we should rather compare directly the two states $\rho_{A_1B_1A_2B_2}$ and $\rho_{A_1B_1}\otimes \rho_{A_2B_2}$. And indeed, by doing so, the entanglement cost turns out to obey the conjectured inequality. This is our first main result, contained in Theorem~\ref{thm:product} below. The proof uses the convex split lemma originally introduced by Anshu et al.~\cite{ADJ,AJW}. Following this construction, we hide a small number of copies of the joint state among many copies of the product of its marginals by shuffling the two rows independently.
	In Theorem~\ref{thm:channel}, we show that an extension of this argument also applies to quantum channels, allowing us to establish an analogous result for the parallel channel entanglement cost~\cite{BBCW,WildeSimulation}.
	However, we show that a careful analysis of the error of entanglement dilution reveals that correlations \emph{do} affect its performance: specifically, our Theorem~\ref{thm:sc} shows that the strong converse exponent, i.e.\ the rate of decay of the fidelity of dilution, reduces by a factor that depends linearly on the number of involved factors.
	
	The remainder of this paper is organized as follows. Section~\ref{sec:states} establishes product optimality for states. Section~\ref{sec:channel} extends the result to parallel simulation of quantum channels. Section~\ref{sec:transfer} analyzes the strong converse exponent of entanglement dilution. Section~\ref{sec:applications} develops applications to broadcast regularization, quantum communication with a complete measurement record, and classical capacities. Among these applications, Corollary~\ref{cor:msw} gives a regularized Matsumoto--Shimono--Winter correspondence~\cite{MSW} 
	where the unassisted classical capacity is expressed as an optimization over a single input state, with the multi-letter regularization absorbed into the entanglement cost; a product average suffices asymptotically, while individual signal states may remain entangled across uses. Moreover, Theorem~\ref{thm:potential} yields an analogous duality between the \emph{conditional entanglement cost} and the potential classical capacity.

	\subsection{Relation to concurrent work}\label{sec:concurrent}
	
	During the preparation of this paper, several works with overlapping results appeared. Specifically, Schmitt~\cite[Theorem~1.1]{Schmitt} and Mazzola, Renner, and Sutter~\cite[Theorem~2.2]{MRS} independently proved the state inequality in Theorem~\ref{thm:product}; subsequent works by Parentin and Ganardi~\cite{ParentinGanardi} and Wyderka et al.~\cite{WyderkaEtAl} that appeared on the next day also obtained the same result.
	
	While it remains unclear to us how to handle issues of independence and priority of scientific findings in the current era of AI-assisted research, we decided to nevertheless post this manuscript as we believe that our formulation of the results can be useful in understanding some aspects of the setting that connects all these recent works. First, compared to the works of~\cite{Schmitt} and ~\cite{MRS}, our approach gives a simple proof of the product-optimality inequality shown in those works by hiding a small fraction of correlated pairs through independent permutations, allowing us to use a basic convex split argument to bound the Schmidt weight lost in dilution. Our channel argument proceeds analogously, controlling the distance uniformly over inputs. The work~\cite{WyderkaEtAl} shares a similar proof technique with ours, although formulated in a rather different way and with technical differences.  Ref.~\cite{ParentinGanardi} is instead motivated by investigating connections between entanglement cost and correlated catalysis.
	
	Furthermore, while exploring the fundamental mechanism underlying Theorem~\ref{thm:product}, we obtained an AI-generated argument for distributed decoupling, closely related to Mazzola, Renner, and Sutter's construction of a decorrelation channel with a sublinear increase in entanglement~\cite[Lemma~2.3]{MRS}. Our argument suggests that the same decoupling task can be accomplished by local operations and classical communication (LOCC) using only $o(n)$ auxiliary Bell pairs for arbitrary bipartite states. We do not yet have a complete understanding of that result and we have thus refrained from including it in this paper; instead, we provide a companion note describing the proof and its Lean formalization~\cite{LOCCDecoupling}.

	\vspace{10pt}
	\noindent\textbf{AI disclosure.} The precise technical statements of the result of this paper were obtained during conversations with Large Language Models (LLMs) ChatGPT 6.2 Astra and 6.3 Astra, and subsequently reinterpreted and extended by the authors. 
	Initially, we obtained the regularized Matsumoto--Shimono--Winter correspondence during a conversation with ChatGPT 6.2 Astra about the computability of the classical capacity of quantum channels. While simplifying the proof, we developed Theorem~\ref{thm:product} using the idea of reshuffling and convex splitting. Such a proof strategy was later used to obtain the other results mentioned in this paper. 
	The authors have independently verified all AI-assisted mathematical content in this paper and take full responsibility for the results of the manuscript. Most of this paper was written by the authors, with the assistance of LLMs in polishing the text.
	
	\section{Entanglement cost of a joint state}\label{sec:states}

	In what follows, we will denote a maximally entangled state of local dimension $M$ by $\Phi_M$, so that $\Phi_{2^m}$ consists of $m$ Bell pairs. The free operations in the quantum resource theory of entanglement are those that can be implemented with local operations and unlimited classical communication (LOCC).
	As error criteria, we use squared fidelity and purified distance,
	\[
	F(\rho,\sigma)=\|\sqrt{\rho}\sqrt{\sigma}\|_1^2,\qquad
	P(\rho,\sigma)=\sqrt{1-F(\rho,\sigma)}.
	\]
	The purified distance obeys the triangle inequality and is contractive under channels~\cite{TCR}. Appending a fixed state and tracing it out
	are both channels, so $P(\rho\otimes\tau,\sigma\otimes\tau)=P(\rho,\sigma)$. The \emph{entanglement cost} of a bipartite state $\rho_{AB}$ is
	the infimum of the rates, in Bell pairs per copy, at which Alice
	and Bob can prepare tensor powers of $\rho_{AB}$ by LOCC with
	vanishing error~\cite{HHT}. Formally,
	\[
	\EC(\rho_{AB})
	:=\inf\left\{R\ge 0\,\middle|\,
	\lim_{m\to\infty}\inf_{\Lambda_m\in\mathrm{LOCC}}
	P\!\left(\Lambda_m\!\left(\Phi_2^{\otimes\lceil mR\rceil}\right),
	\rho_{AB}^{\otimes m}\right)=0\right\},
	\]
	where the inner infimum is over all LOCC channels $\Lambda_m$
	with output registers $A^m$ for Alice and $B^m$ for Bob. Our main result is the following.
	
	\begin{theorem}[Product optimality for states]\label{thm:product}
		For every four-partite state $\rho_{A_1B_1A_2B_2}$,
		\begin{equation}
			\EC(\rho_{A_1B_1A_2B_2})
			\ge \EC(\rho_{A_1B_1}\otimes\rho_{A_2B_2}).
			\label{eq:product}
		\end{equation}
		Both costs are evaluated across $A_1A_2:B_1B_2$.
	\end{theorem}
	
	Suppose, towards a contradiction, that
	$\Delta := \EC(\rho_{A_1B_1}\otimes\rho_{A_2B_2})
	-\EC(\rho_{A_1B_1A_2B_2})>0$. Alice and Bob want to prepare many independent copies of
	$\rho_{A_1B_1}\otimes\rho_{A_2B_2}$. If they prepare the joint
	state $\rho_{A_1B_1A_2B_2}$ in a fraction $t$ of the positions
	instead, they save $\Delta t$ ebits per copy in the asymptotic
	limit. Each pair still has the desired marginal, but the two
	pairs in every replaced position can now be correlated.
	
\begin{figure}[tb]
		\centering
		\begingroup
		\definecolor{inkfig}{HTML}{13293C}
		\definecolor{bluefig}{HTML}{265988}
		\definecolor{greenfig}{HTML}{00766D}
		\definecolor{rustfig}{HTML}{C94C1C}
		\definecolor{palefig}{HTML}{C7D4DC}
		\resizebox{\linewidth}{!}{%
			\begin{tikzpicture}[x=1bp,y=1bp,color=inkfig,text=inkfig,
				font=\sffamily\fontsize{8.6}{10}\selectfont,
				line cap=round,line join=round,inner sep=1pt,
				heading/.style={anchor=west,font=\sffamily\bfseries\fontsize{9.4}{11}\selectfont},
				baseeq/.style={font=\fontsize{9.8}{11}\selectfont}]
				\path[use as bounding box] (0,0) rectangle (524,128);
				\draw[palefig,line width=.6bp] (244,3)--(244,126) (371,3)--(371,126);
				\node[heading] at (0,119) {(a)\quad Hiding a correlated pair};
				\node[heading] at (252,119) {(b)\quad Schmidt tail};
				\node[heading] at (380,119) {(c)\quad Cost per copy};
				\foreach \i in {0,...,4}{
					\fill[bluefig!6,rounded corners=4bp]
					({13+15*\i},47) rectangle ++(11,46);
				}
				\fill[rustfig!10,rounded corners=4bp] (88,47) rectangle ++(11,46);
				\draw[rustfig,line width=2.1bp] (93.5,54)--(93.5,86);
				\node[bluefig] at (5,86) {$X$};
				\node[greenfig] at (5,54) {$Y$};
				\draw[decorate,decoration={brace,amplitude=2bp}] (13,94)--(84,94);
				\draw[rustfig,decorate,decoration={brace,amplitude=2bp}] (88,94)--(99,94);
				\node at (48,103) {$(\rho_X\otimes\rho_Y)^{\otimes(r-1)}$};
				\node[rustfig] at (94,103) {$\rho_{XY}$};
				\node at (190,103) {$r^2$ possible placements};
				\foreach \i in {0,...,5}{
					\foreach \j in {0,...,5}{
						\draw[palefig,line width=.5bp]
						({153+15*\i},86) .. controls +(0,-13) and +(0,13) .. ({153+15*\j},54);
					}
				}
				\draw[white,line width=4bp] (168,86) .. controls +(0,-13) and +(0,13) .. (213,54);
				\draw[rustfig,line width=2.1bp] (168,86) .. controls +(0,-13) and +(0,13) .. (213,54);
				\foreach \start in {18.5,153}{
					\foreach \i in {0,...,5}{
						\draw[bluefig,fill=bluefig!13,line width=.9bp] ({\start+15*\i},86) circle (3.9bp);
						\draw[greenfig,fill=greenfig!18,rounded corners=.6bp,line width=.9bp]
						({\start+15*\i-3.5},50.5) rectangle ++(7,7);
					}
				}
				\foreach \y/\clr in {86/bluefig,54/greenfig}{
					\draw[->,\clr,line width=1bp] (105,{\y+3}) .. controls +(16,0) and +(-16,0) .. (142,{\y-3});
					\draw[white,line width=3bp] (105,{\y-3}) .. controls +(16,0) and +(-16,0) .. (142,{\y+3});
					\draw[->,\clr,line width=1bp] (105,{\y-3}) .. controls +(16,0) and +(-16,0) .. (142,{\y+3});
				}
				\node[baseeq] at (124,70) {$\Sh_r$};
				\node at (56,37) {$r=N-j+1$};
				\node at (190,37) {$P(\theta_{j-1},\theta_j)=O(1/r)$};
				\node[baseeq] at (122,14) {$P\bigl(\theta_n,(\rho_X\otimes\rho_Y)^{\otimes N}\bigr)
					=O(t)$};
				\foreach \h [count=\j from 0] in {48,39.6,31,25.4,20.2,16.1,13.5,10.7,8.5,6.7,5.1,3.9,3,2.1,1.5,1.1}{
					\ifnum\j<6
					\fill[bluefig!69] ({259+6*\j},46) rectangle ++(4.8,\h);
					\else
					\fill[greenfig] ({297+6*(\j-6)},46) rectangle ++(4.8,\h);
					\fi
				}
				\draw[line width=.7bp] (257,46)--(358,46);
				\draw[densely dashed] (295.4,46)--(295.4,95);
				\node at (264,103) {$\lambda_{i,j}$};
				\node at (261,37) {$1$};
				\node at (291,37) {$M_N$};
				\node at (354,37) {$D$};
				\draw[greenfig,decorate,decoration={brace,amplitude=2bp}] (297,64)--(356,64);
				\node[greenfig] at (326.5,74) {Tail $u_i$};
				\node[baseeq,greenfig] at (307,14) {$\sum_i p_i u_i\le e_N^2$};
				\draw[->] (389,45)--(517,45);
				\draw[->] (389,45)--(389,107);
				\draw[greenfig,line width=1.5bp] plot[domain=0:.285,samples=51]
				({389+425*\x},{45+371*(\x/(1-\x))^2});
				\draw[rustfig,dashed,line width=1.35bp] (389,45)--(510.125,79.55);
				\node at (383,40) {$0$};
				\node at (502,36) {$t=1/q$};
				\node[anchor=west] at (395,98) {If $\Delta>0$};
				\node[anchor=west,rustfig] at (395,85) {Saving $\Delta t$};
				\draw[->,rustfig] (419,79)--(432,59);
				\node[greenfig] at (499,63) {Penalty};
				\node[greenfig] at (499,53) {$O(t^2)$};
				\draw[->,greenfig] (481,57)--(466,61);
				\node[baseeq] at (448,14) {$\EC(\rho_{XY})\ge\EC(\rho_X\otimes\rho_Y)$};
			\end{tikzpicture}%
		}
		\endgroup
		\caption{\label{fig:product-proof}%
			Two estimates behind Theorem~\ref{thm:product}.
			(a) In the $j$th comparison, a single copy of $\rho_{XY}$ can
			occupy any of $r^2$ pairs of slots, where $r=N-j+1$.
			The faint links show alternative placements. The protocol
			itself shuffles only once. Lemma~\ref{lem:split} gives the
			bound for a single replacement.
			(b) In a suitable decomposition of the exact target, the mean
			Schmidt weight beyond rank $M_N$ is at most the squared error
			$e_N^2$.
			(c) The reduction in cost per copy at replacement fraction $t=1/q$ is $\Delta t$, which exceeds the correction
			$[\widetilde Q_2(\rho_{XY}\Vert\rho_X\otimes\rho_Y)-1][t/(1-t)]^2\log d$
			for all sufficiently small $t$. The curves illustrate the
			orders in $t$.}
	\end{figure}
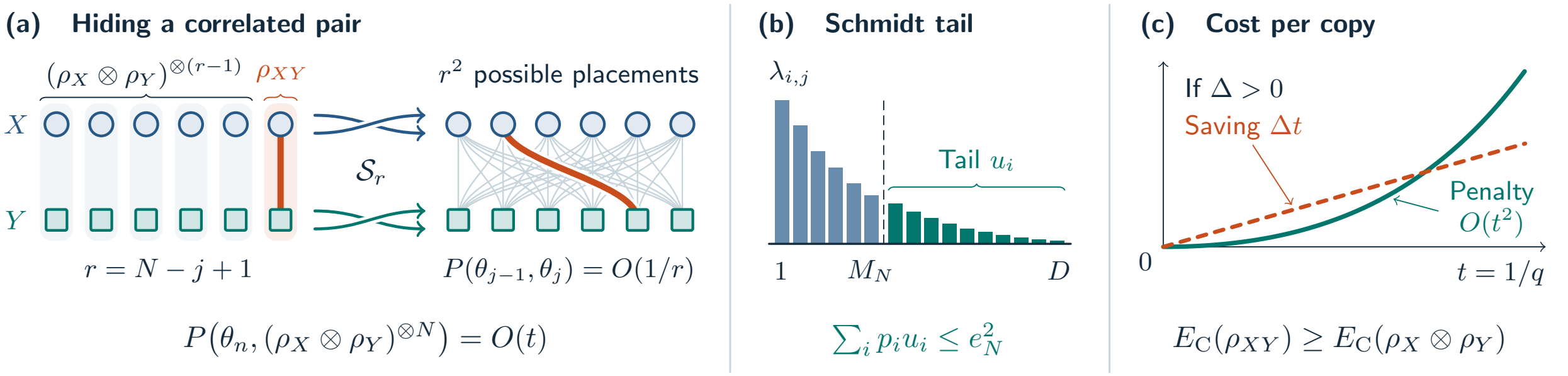

	Write $X=A_1B_1$ and $Y=A_2B_2$. In the proof of
	Theorem~\ref{thm:product}, $\rho_{XY}$ denotes the joint state and
	$\rho_X\otimes\rho_Y$ the product of its marginals. We identify
	tensor products that differ only in the order of their labelled registers.
	As illustrated in Fig.~\ref{fig:product-proof}, shuffling the $X$ and $Y$ registers independently hides the replacements
	within purified distance $O(t)$ of the target
	(Lemma~\ref{lem:split}). At fixed $t$ this error need not
	vanish as the block grows. The key point is that it contributes
	only $O(t^2)$ per copy to our upper bound on the entanglement
	of formation of the exact target (Lemma~\ref{lem:tail}).
	Under the assumption $\Delta>0$, this correction is smaller than $\Delta t$ for all sufficiently small $t>0$.
	
	\subsection{Hiding one correlated pair}
	
	For states $\rho$ and $\sigma$ with $\supp\rho\subseteq\supp\sigma$,
	we write
	\[
	\widetilde Q_2(\rho\Vert\sigma)
	:=\Tr\!\left[(\sigma^{-1/4}\rho\,\sigma^{-1/4})^2\right],
	\qquad
	\widetilde D_2(\rho\Vert\sigma):=\log\widetilde Q_2(\rho\Vert\sigma).
	\]
	Here $\widetilde D_2$ is the sandwiched R\'enyi divergence of
	order two~\cite{MDSFT}. Fix a state $\rho_{XY}$ and an integer
	$r\ge1$. Write $X^r=X_1\cdots X_r$ and $Y^r=Y_1\cdots Y_r$.
	We place a single copy of $\rho_{XY}$ in the indicated registers and fill each unused slot with its marginal. Randomizing the position of $Y$ alone, or the positions of $X$ and $Y$ independently, gives the respective states
	\begin{equation}
		\begin{aligned}
			\sigma_r^{(1)}
			&:=\frac1r\sum_{j=1}^r
			\rho_{XY_j}\otimes\bigotimes_{b\ne j}\rho_{Y_b},\\
			\sigma_r^{(2)}
			&:=\frac1{r^2}\sum_{i,j=1}^r
			\rho_{X_iY_j}\otimes\bigotimes_{a\ne i}\rho_{X_a}
			\otimes\bigotimes_{b\ne j}\rho_{Y_b}.
		\end{aligned}
		\label{eq:placement}
	\end{equation}
	The first state is the original convex-split state~\cite{ADJ}.
	We use the same $L_2$ argument as Cheng and Gao~\cite[proof of Lemma~2]{CG}. 
	Expanding the square in $\widetilde Q_2$ gives $r$ diagonal terms,
	each equal to $\widetilde Q_2(\rho_{XY}\Vert\rho_X\otimes\rho_Y)$.
	For two distinct positions, the marginal $\rho_Y$ in one placement
	cancels the two factors of $\rho_Y^{-1/2}$ at the position selected
	by the other. Tracing out the $Y$ registers then gives
	$\Tr(\rho_X\rho_X^{-1/2}\rho_X\rho_X^{-1/2})=1$
	for each of the $r(r-1)$ cross terms. Dividing by $r^2$ then gives
	\[
	\widetilde Q_2\bigl(\sigma_r^{(1)}
	\Vert\rho_X\otimes\rho_Y^{\otimes r}\bigr)-1
	=\frac{\widetilde Q_2(\rho_{XY}\Vert\rho_X\otimes\rho_Y)-1}{r}.
	\]
	The two independent placements in $\sigma_r^{(2)}$ appear in
	Ref.~\cite[Lemma~3]{AJW} and in Fig.~\ref{fig:product-proof}(a).
	Each random placement divides the excess of
	$\widetilde Q_2$ over one by a factor of $r$.

	\begin{lemma}[Convex splitting in one or both rows]\label{lem:split}
		For every state $\rho_{XY}$ and every integer $r\ge1$, the states
		in Eq.~\eqref{eq:placement} satisfy
		\begin{equation}
			\begin{aligned}
				P\bigl(\sigma_r^{(1)},\rho_X\otimes\rho_Y^{\otimes r}\bigr)
				&\le\frac{\sqrt{\widetilde Q_2(\rho_{XY}\Vert\rho_X\otimes\rho_Y)-1}}{\sqrt r},\\
				P\bigl(\sigma_r^{(2)},\rho_X^{\otimes r}\otimes\rho_Y^{\otimes r}\bigr)
				&\le\frac{\sqrt{\widetilde Q_2(\rho_{XY}\Vert\rho_X\otimes\rho_Y)-1}}{r}.
			\end{aligned}
			\label{eq:split}
		\end{equation}
	\end{lemma}
	
	\begin{proof}
		We have $\supp\rho_{XY}\subseteq\supp(\rho_X\otimes\rho_Y)$.
		Moreover, $\Tr_X\sigma_r^{(1)}=\rho_Y^{\otimes r}$ and
		$\Tr_{Y^r}\sigma_r^{(1)}=\rho_X$. 
		Summing over $j$ first in Eq.~\eqref{eq:placement} gives
		\[
		\sigma_r^{(2)}
		=\frac1r\sum_{i=1}^r
		(\sigma_r^{(1)})_{X_iY^r}\otimes\bigotimes_{a\ne i}\rho_{X_a},
		\]
		where we have relabelled $X$ as $X_i$. This is precisely the
		one-row construction applied to $\sigma_r^{(1)}$, with $Y^r$
		held fixed and $X$ hidden among $r-1$ copies of $\rho_X$.
		Applying the identity once more gives the two-row formula
		(see also Ref.~\cite[Eq.~(3.27)]{BCG})
		\[
		\begin{aligned}
			\widetilde Q_2\bigl(\sigma_r^{(2)}
			\Vert\rho_X^{\otimes r}\otimes\rho_Y^{\otimes r}\bigr)-1
			&=\frac1r\bigl[\widetilde Q_2\bigl(\sigma_r^{(1)}
			\Vert\rho_X\otimes\rho_Y^{\otimes r}\bigr)-1\bigr]\\
			&=\frac1{r^2}\bigl[\widetilde Q_2(\rho_{XY}
			\Vert\rho_X\otimes\rho_Y)-1\bigr].
		\end{aligned}
		\]
		Finally, with our squared fidelity convention, monotonicity in the R\'enyi order~\cite[Theorem~7]{MDSFT} gives
		$-\log F(\rho,\sigma)=\widetilde D_{1/2}(\rho\Vert\sigma)
		\le\widetilde D_2(\rho\Vert\sigma)$. Hence
		\[
		P(\rho,\sigma)^2=1-F(\rho,\sigma)
		\le 1-\frac{1}{\widetilde Q_2(\rho\Vert\sigma)}
		\le \widetilde Q_2(\rho\Vert\sigma)-1.
		\]
		Applying this bound to $\sigma_r^{(1)}$ and $\sigma_r^{(2)}$
		and the corresponding products of their marginals give
		Eq.~\eqref{eq:split}.
	\end{proof}
	
	Let $\Sh_r$ independently permute the two rows uniformly at
	random and discard the permutation labels. Then
	\[
	\Sh_r\!\left[(\rho_X\otimes\rho_Y)^{\otimes(r-1)}
	\otimes\rho_{XY}\right]=\sigma_r^{(2)}.
	\]
	
	\subsection{The cost of a preparation error}
	
	We next bound the entanglement of formation of the exact target
	from the performance of an approximate preparation. The distinction
	between distance and infidelity is essential here. A continuity bound
	linear in $P$ would give an $O(t)$ correction, which need not be smaller than $\Delta t$.
	
	For a bipartite state $\tau_{AB}$, let $D=\min\{\dim A,\dim B\}$.
	For each pure-state ensemble
	$\mathcal E=\{p_i,|\psi_i\rangle\}_i$ of $\tau$, write
	$\lambda_i=(\lambda_{i,1},\ldots,\lambda_{i,D})$ for the squared
	Schmidt coefficients of $|\psi_i\rangle$ in nonincreasing order,
	padded with zeros. Recall that
	the entanglement of formation is
	$\EF(\tau)=\min_{\mathcal E}\sum_i p_i H(\lambda_i)$,
	where $H$ is the Shannon entropy~\cite{BDSW}. We will use the
	regularization formula~\cite{HHT,YKHL}
	\[
	\EC(\tau)=\lim_{m\to\infty}\frac{\EF(\tau^{\otimes m})}{m}
	=\inf_{m\ge1}\frac{\EF(\tau^{\otimes m})}{m}.
	\]
	\begin{lemma}[From dilution fidelity to formation]\label{lem:tail}
		If $\nu_{AB}$ can be prepared by LOCC from a maximally entangled
		state of Schmidt rank $M$, then for every target $\tau_{AB}$,
		\begin{equation}
			\EF(\tau)\le\log M+1+P(\nu,\tau)^2\log D .
			\label{eq:penalty}
		\end{equation}
	\end{lemma}
	
	\begin{proof}
		If $M\ge D$, the bound follows from $\EF(\tau)\le\log D$.
		For general $M$, extend the Schmidt lists by zeros beyond $D$
		and let $u_i=\sum_{j>M}\lambda_{i,j}$.
		We use the one-shot dilution formula~\cite{Hayashi,Matsumoto,Bowen}
		in the form given by Buscemi and Datta~\cite[Lemma~1]{BD}, i.e.,
		\begin{equation}
			F_{\mathrm{dil}}(\tau,M)
			:=\max_{\Lambda\in\mathrm{LOCC}}F\bigl(\Lambda(\Phi_M),\tau\bigr)
			=\max_{\mathcal E}\sum_i p_i\sum_{j=1}^{M}\lambda_{i,j}.
			\label{eq:bd}
		\end{equation}
		The maximum on the right is over all pure-state decompositions
		$\tau=\sum_i p_i|\psi_i\rangle\langle\psi_i|$. It is attained by
		compactness of the convex hull of pure states paired with their
		retained Schmidt weight. For any such decomposition,
		the average weight retained in the first $M$ Schmidt terms is
		\[
		\sum_i p_i\sum_{j=1}^{M}\lambda_{i,j}
		=\sum_i p_i(1-u_i)
		=1-\sum_i p_i u_i.
		\]
		Maximizing over $\mathcal E$ therefore gives
		$F_{\mathrm{dil}}(\tau,M)=1-\min_{\mathcal E}\sum_i p_i u_i$.
		Rearranging, we obtain
		\begin{equation}
			\min_{\mathcal E}\sum_i p_i u_i
			=1-\max_{\Lambda\in\mathrm{LOCC}}F\bigl(\Lambda(\Phi_M),\tau\bigr)
			\le 1-F(\nu,\tau)=P(\nu,\tau)^2 .
			\label{eq:dilution}
		\end{equation}
		The inequality holds because the protocol preparing $\nu$ is one candidate in the maximum. Fix an ensemble attaining the minimum on the left. It decomposes the exact target $\tau$ and need not minimize $\EF$.
		For $M<D$, the entropy chain rule for the split after the first $M$ entries gives
		\begin{equation}
			H(\lambda_i)
			\le h_2(u_i)+(1-u_i)\log M+u_i\log(D-M)
			\le 1+\log M+u_i\log D .
			\label{eq:entropy}
		\end{equation}
		Here, $h_2$ is the binary entropy. The two conditional entropies
		are bounded by the logarithms of their support sizes.
		Averaging Eq.~\eqref{eq:entropy} over the chosen ensemble and
		using Eq.~\eqref{eq:dilution} gives
		\begin{equation}
			\EF(\tau)\le\sum_i p_i H(\lambda_i)
			\le 1+\log M+\Bigl(\sum_i p_i u_i\Bigr)\log D
			\le 1+\log M+P(\nu,\tau)^2\log D .
			\label{eq:average}
			\qedhere
		\end{equation}
	\end{proof}
	
	\subsection{Replacing a small fraction of a block}
	
	\begin{proof}[Proof of Theorem~\ref{thm:product}]
		Denote $X=A_1B_1$ and $Y=A_2B_2$. Fix an integer $q\ge2$ and put $N=qn$. Consider that Alice and Bob's goal is to prepare $(\rho_X\otimes\rho_Y)^{\otimes N}$. To do this approximately using some correlated ones $\rho_{XY}$, they prepare $(q-1)n$ copies of $\rho_X\otimes\rho_Y$ and $n$ copies of $\rho_{XY}$ and apply a single shuffle $\Sh_N$, which is an LOCC operation. In each row, Alice and Bob apply the same uniform permutation to their respective subsystems. They choose the two permutations independently and discard both labels.

		First, we will analyse the preparation error of this protocol and consider the exact preparations of the two blocks. To this end, let us introduce intermediate states
		\begin{equation}
			\theta_j:=\Sh_N\!\left[
			(\rho_X\otimes\rho_Y)^{\otimes(N-j)}
			\otimes\rho_{XY}^{\otimes j}\right],
			\qquad j=0,\ldots,n.
			\label{eq:hybrid}
		\end{equation}
		The two endpoints are the target state $\theta_0=(\rho_X\otimes\rho_Y)^{\otimes N}$ and the output $\theta_n$ of the protocol. Fix $1\le j\le n$ and set $r=N-j+1$. Before the shuffle,
		the inputs for $\theta_{j-1}$ and $\theta_j$ differ only at
		position $r$, where $\rho_X\otimes\rho_Y$ is replaced by
		$\rho_{XY}$. The last $j-1$ positions contain the same tensor
		factor $\rho_{XY}^{\otimes(j-1)}$ in both inputs.
		
		We may first shuffle only the first $r$ positions of each row.
		Indeed, for any permutation $\pi$ of these positions, extended
		by the identity on the rest, the map $\pi'\mapsto\pi'\pi$
		is a bijection on the permutations of all $N$ positions.
		The final uniform shuffle thus absorbs the preliminary shuffle in
		each row. On the first $r$ positions the preliminary shuffle fixes
		the product input for $\theta_{j-1}$ and produces $\sigma_r^{(2)}$
		of Lemma~\ref{lem:split} for $\theta_j$. Hence
		\[
		\begin{aligned}
			\theta_{j-1}
			&=\Sh_N\!\left[
			(\rho_X\otimes\rho_Y)^{\otimes r}
			\otimes\rho_{XY}^{\otimes(j-1)}\right],\\
			\theta_j
			&=\Sh_N\!\left[
			\sigma_r^{(2)}\otimes\rho_{XY}^{\otimes(j-1)}\right].
		\end{aligned}
		\]
		Consequently,
		\begin{equation}
			P(\theta_{j-1},\theta_j)
			\overset{\mathrm{(i)}}{\le}
			P\bigl(\sigma_r^{(2)},\rho_X^{\otimes r}\otimes\rho_Y^{\otimes r}\bigr)
			\overset{\mathrm{(ii)}}{\le}
			\frac{\sqrt{\widetilde Q_2(\rho_{XY}\Vert\rho_X\otimes\rho_Y)-1}}{N-j+1}.
			\label{eq:adjacent}
		\end{equation}
		In (i) we used contractivity under $\Sh_N$~\cite[Lemma~7]{TCR}
		and cancelled the common factor $\rho_{XY}^{\otimes(j-1)}$
		by multiplicativity of fidelity. In (ii) we used the second
		bound in Eq.~\eqref{eq:split}. As Fig.~\ref{fig:product-proof}(a)
		illustrates, the newly inserted copy can occupy any of the
		$r^2$ pairs of slots in the first $r$ positions.
		The triangle inequality~\cite[Lemma~5]{TCR} now gives
		\begin{equation}
			\begin{aligned}
				P(\theta_n,\theta_0)
				&\le\sum_{j=1}^n P(\theta_{j-1},\theta_j)\\
				&\le\sum_{j=1}^n
				\frac{\sqrt{\widetilde Q_2(\rho_{XY}\Vert\rho_X\otimes\rho_Y)-1}}{N-j+1}
				\le\frac{\sqrt{\widetilde Q_2(\rho_{XY}\Vert\rho_X\otimes\rho_Y)-1}}{q-1},
			\end{aligned}
			\label{eq:batch}
		\end{equation}
		where the last inequality uses $N-j+1\ge(q-1)n+1$. 
		At fixed $q$, Eq.~\eqref{eq:batch} need not give a vanishing
		error. We now include the errors incurred in preparing the two
		blocks. Put $m=(q-1)n$, so that $N=m+n$, and fix rates
		\[
		R_{\rm prod}>\EC(\rho_X\otimes\rho_Y),
		\qquad R_{\rm joint}>\EC(\rho_{XY}).
		\]
		Let $\widetilde\rho^{\,\rm prod}_m$ and
		$\widetilde\rho^{\,\rm joint}_n$ be the outputs of independent
		preparations of the product and joint blocks at these rates.
		Together the Bell pairs used in the two protocols form a
		maximally entangled state of Schmidt rank $M_N$, where
		\begin{equation}
			\log M_N
			=\lceil mR_{\rm prod}\rceil+\lceil nR_{\rm joint}\rceil
			\le n\bigl[(q-1)R_{\rm prod}+R_{\rm joint}\bigr]+2.
			\label{eq:budget}
		\end{equation}
		Denote the sum of the two preparation errors before the shuffle by
		\begin{equation}
			\delta_N:=
			P\bigl(\widetilde\rho^{\,\rm prod}_m,
			(\rho_X\otimes\rho_Y)^{\otimes m}\bigr)
			+P\bigl(\widetilde\rho^{\,\rm joint}_n,\rho_{XY}^{\otimes n}\bigr).
			\label{eq:preparation}
		\end{equation}
		At fixed $q$, both block lengths diverge as $n\to\infty$.
		Since the rates exceed the respective costs, the preparations
		can be chosen so that $\delta_N\to0$. Note that the actual output is
		$\nu_N=\Sh_N(\widetilde\rho^{\,\rm prod}_m
		\otimes\widetilde\rho^{\,\rm joint}_n)$.
		Contractivity and the triangle inequality give
		\[
		P(\nu_N,\theta_n)
		\le P\bigl(\widetilde\rho^{\,\rm prod}_m
		\otimes\widetilde\rho^{\,\rm joint}_n,
		(\rho_X\otimes\rho_Y)^{\otimes m}
		\otimes\rho_{XY}^{\otimes n}\bigr)\le\delta_N.
		\]
		For the last inequality, replace the two approximate blocks by
		their exact targets one at a time and cancel the common tensor
		factor in each distance. Combining this with Eq.~\eqref{eq:batch}
		yields
		\begin{equation}
			\begin{aligned}
				e_N:=P(\nu_N,\theta_0)
				&\le P(\nu_N,\theta_n)+P(\theta_n,\theta_0)\\
				&\le\delta_N+\frac{\sqrt{\widetilde Q_2(\rho_{XY}\Vert\rho_X\otimes\rho_Y)-1}}{q-1}.
			\end{aligned}
			\label{eq:actual}
		\end{equation}
		We apply Lemma~\ref{lem:tail} to the exact target $\theta_0$
		and the actual output $\nu_N$, using Eq.~\eqref{eq:actual} to
		bound the error. With $d=\min\{\dim(A_1A_2),\dim(B_1B_2)\}$,
		we obtain
		\begin{equation}
			\begin{aligned}
				\EC(\rho_X\otimes\rho_Y)
				&\overset{\mathrm{(i)}}{\le}\frac{\EF(\theta_0)}{N}\\
				&\overset{\mathrm{(ii)}}{\le}\frac{\log M_N+1}{N}+e_N^2\log d\\
				&\overset{\mathrm{(iii)}}{\le}
				\left(1-\frac1q\right)R_{\rm prod}+\frac{R_{\rm joint}}q
				+\frac3N\\
				&\quad+\left(\delta_N+
				\frac{\sqrt{\widetilde Q_2(\rho_{XY}\Vert\rho_X\otimes\rho_Y)-1}}{q-1}
				\right)^2\log d.
			\end{aligned}
			\label{eq:finite}
		\end{equation}
		Step (i) bounds the infimum in the regularization formula by
		its term at block length $N$, since $\theta_0=(\rho_X\otimes\rho_Y)^{\otimes N}$.
		Step (ii) applies Eq.~\eqref{eq:penalty} with target $\theta_0$,
		preparation $\nu_N$, and $D=d^N$. The green bars in
		Fig.~\ref{fig:product-proof}(b) represent the Schmidt weights
		beyond rank $M_N$ in ensemble member $i$. Their sum is $u_i$.
		By Eq.~\eqref{eq:dilution}, the exact target admits a decomposition
		with $\sum_i p_i u_i\le e_N^2$. This gives the quadratic correction
		per copy in (ii). Step (iii) uses Eqs.~\eqref{eq:budget}
		and~\eqref{eq:actual}.
		
		Let $n\to\infty$ at fixed $q$, $R_{\rm prod}$, and $R_{\rm joint}$.
		Since $\delta_N\to0$ and $N=qn\to\infty$, Eq.~\eqref{eq:finite}
		gives
		\begin{equation}
			\EC(\rho_X\otimes\rho_Y)
			\le\left(1-\frac1q\right)R_{\rm prod}
			+\frac{R_{\rm joint}}q+\frac{\bigl[\widetilde Q_2(\rho_{XY}\Vert\rho_X\otimes\rho_Y)-1\bigr]\log d}{(q-1)^2}.
			\label{eq:rate}
		\end{equation}
		The last term is independent of the two rates. Letting them
		decrease to their respective costs and rearranging gives
		\begin{equation}
			\frac{\EC(\rho_X\otimes\rho_Y)-\EC(\rho_{XY})}{q}
			\le \frac{\bigl[\widetilde Q_2(\rho_{XY}\Vert
				\rho_X\otimes\rho_Y)-1\bigr]\log d}{(q-1)^2}.
			\label{eq:comparison}
		\end{equation}
		For $t=1/q$ the left-hand side is $\Delta t$, while the
		right-hand side is
		$[\widetilde Q_2(\rho_{XY}\Vert\rho_X\otimes\rho_Y)-1][t/(1-t)]^2\log d$
		[Fig.~\ref{fig:product-proof}(c)]. Multiplying by $q$ and
		letting $q\to\infty$ yields $\Delta\le0$, as claimed.
	\end{proof}
	
	For $k$ pairs, write $X_i=A_iB_i$ for $i=1,\ldots,k$.
	Apply Theorem~\ref{thm:product} to one pair at a time, grouping
	\emph{all} the other pairs together, including those already separated.
	This gives
	\begin{equation}
		\EC(\rho_{X_1\cdots X_k})\ge\EC\left(\bigotimes_{i=1}^k\rho_{X_i}\right).
		\label{eq:product-k}
	\end{equation}
	
	\section{Entanglement cost of a joint channel}\label{sec:channel}
	
	As discussed in Sec.~\ref{sec:intro}, preparing two states jointly may require less entanglement than preparing them separately, even when the target state is a product. Theorem~\ref{thm:product} shows that allowing correlations between the two pairs cannot reduce the cost any further. We then demonstrate the same phenomenon in a broader task of quantum channel simulation. For two noisy quantum links that act independently, Alice and Bob are free to simulate them jointly. Nevertheless, the product channel minimizes the entanglement cost among all joint channels with prescribed marginals.

	\subsection{Parallel simulation and marginal channels}
	
	For a channel $\mathcal N:A\to B$, Alice receives all $m$ inputs
	at once and Bob must produce all $m$ outputs. At rate $R\ge0$,
	an LOCC protocol using $\lceil mR\rceil$ Bell pairs induces a
	channel $\widetilde{\mathcal N}_m:A^m\to B^m$. The \emph{parallel
		entanglement cost} $\EC^\parallel(\mathcal N)$ is the infimum of
	rates for which such protocols can achieve~\cite{BBCW,WildeSimulation}
	\begin{equation}
		\lim_{m\to\infty}
		\bigl\|\widetilde{\mathcal N}_m-\mathcal N^{\otimes m}\bigr\|_\diamond=0 .
		\label{eq:parallel-cost}
	\end{equation}
	The diamond norm requires the same simulation to work for every
	input, including inputs entangled across uses and with an
	inaccessible reference.
	
	Let $\mathcal N_1:A_1\to B_1$ and $\mathcal N_2:A_2\to B_2$ be
	two channels. A joint channel $\mathcal M:A_1A_2\to B_1B_2$ has
	these marginals if
	\begin{equation}
		\Tr_{B_2}\circ\mathcal M=\mathcal N_1\circ\Tr_{A_2},
		\qquad
		\Tr_{B_1}\circ\mathcal M=\mathcal N_2\circ\Tr_{A_1}.
		\label{eq:channel-marginals}
	\end{equation}
	These are equalities of maps and hence remain valid in the presence
	of an arbitrary reference. For $k$ channels write $A=A_1\cdots A_k$,
	$B=B_1\cdots B_k$, $A_{\ne i}=\bigotimes_{j\ne i}A_j$ and
	$B_{\ne i}=\bigotimes_{j\ne i}B_j$. The marginal conditions are
	\[
	\Tr_{B_{\ne i}}\circ\mathcal M=\mathcal N_i\circ\Tr_{A_{\ne i}},
	\qquad i=1,\ldots,k.
	\]
	We denote the product channel by
	$\mathcal W=\bigotimes_{i=1}^k\mathcal N_i$.
	
	\begin{theorem}[Product optimality for channels]\label{thm:channel}
		Let $\mathcal M:A\to B$ have marginal channels
		$\mathcal N_i:A_i\to B_i$ for $i=1,\ldots,k$. Then
		\begin{equation}
			\EC^\parallel(\mathcal M)\ge
			\EC^\parallel\!\left(\bigotimes_{i=1}^k\mathcal N_i\right).
			\label{eq:channel-product}
		\end{equation}
	\end{theorem}

	\subsection{Convex splitting for channels}
	We prove Theorem~\ref{thm:channel} using the same insight of hiding correlations by mixing them with product copies and reshuffling, as in the state case. For states, Alice and Bob could shuffle the pairs after preparation. For channels, permuting the outputs alone would route inputs to the wrong destinations. Instead, Alice permutes the inputs in each row, and Bob undoes the corresponding permutation on the outputs, as in Fig.~\ref{fig:channel-proof}(a). We need to hide the location of a
	joint channel uniformly over the inputs allowed in
	Eq.~\eqref{eq:parallel-cost}. For channels $\mathcal A,\mathcal B:A\to B$, define
	\[
	P_{\rm ch}(\mathcal A,\mathcal B)=\max_{\psi_{RA}}
	P\bigl((\mathrm{id}_R\otimes\mathcal A)(\psi),
	(\mathrm{id}_R\otimes\mathcal B)(\psi)\bigr).
	\]
	Purification and the Schmidt decomposition allow the maximization
	to be restricted to pure $\psi$ with $R\simeq A$. The state
	bounds~\cite{TCR} imply
	\[
	\tfrac12\|\mathcal A-\mathcal B\|_\diamond
	\le P_{\rm ch}(\mathcal A,\mathcal B)
	\le\sqrt{\|\mathcal A-\mathcal B\|_\diamond}.
	\]
	Thus, either distance defines the same vanishing-error cost. For $r$ uses, let $\mathfrak S_r$ average over independent
	uniform permutations of the $r$ inputs in each row, with the
	inverse permutations on the corresponding outputs. This operation
	is free under LOCC and fixes $\mathcal W^{\otimes r}$. For two rows there are $r^2$ placements of one joint channel.
	
	We write $D_2$ for the Petz R\'enyi divergence of order two,
	\[
	D_2(\tau\Vert\sigma)
	=\log\Tr(\tau^2\sigma^{-1})
	=\log\Tr(\tau\sigma^{-1}\tau),
	\]
	where the inverse is taken on $\supp\sigma$. We set
	$D_2(\tau\Vert\sigma)=+\infty$ if $\supp\tau\not\subseteq\supp\sigma$.
	For channels $\mathcal A,\mathcal B:A\to B$, we use
	\[
	\begin{aligned}
		D_2(\mathcal A\Vert\mathcal B)
		&:=\sup_{\psi_{RA}}D_2\bigl(
		(\mathrm{id}_R\otimes\mathcal A)(\psi)\Vert
		(\mathrm{id}_R\otimes\mathcal B)(\psi)\bigr),\\
		Q_2(\mathcal A\Vert\mathcal B)
		&:=2^{D_2(\mathcal A\Vert\mathcal B)}.
	\end{aligned}
	\]
	Here $\psi_{RA}$ is pure with $R\simeq A$. 
	
	\begin{lemma}[Convex splitting for channels]\label{lem:ch-split}
		Let $\mathcal M:A\to B$ have marginal channels
		$\mathcal N_i:A_i\to B_i$ for $i=1,\ldots,k$. For every integer $r\ge1$,
		\begin{equation}
			\mathcal T_r:=\mathfrak S_r
			(\mathcal W^{\otimes(r-1)}\otimes\mathcal M),
			\qquad
			P_{\rm ch}(\mathcal T_r,\mathcal W^{\otimes r})
			\le\frac{\sqrt{\binom{k}{2}Q_2(\mathcal M\Vert\mathcal W)}}r .
			\label{eq:ch-split}
		\end{equation}
	\end{lemma}
	
	\begin{proof}
		We bound the squared distance by a second moment. Two independent
		placements contribute to this moment only if they coincide in
		at least two rows. This event has probability $O(r^{-2})$.
		
		\begin{figure}[tb]
			\centering
			\includegraphics[width=\linewidth]{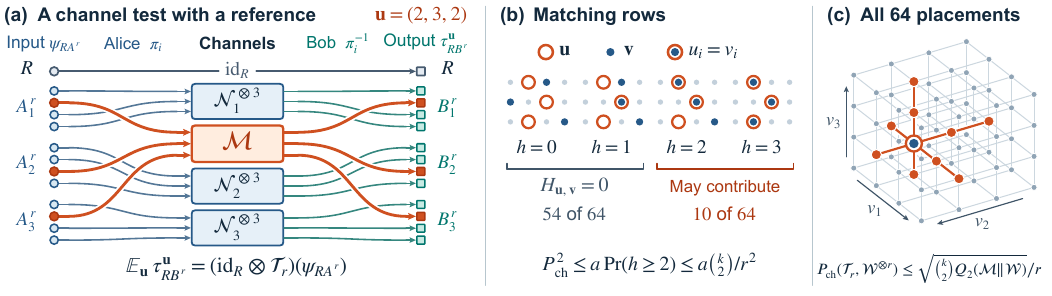}
			\caption{\label{fig:channel-proof}%
				Convex splitting for channels ($k=3$, $r=4$).
				(a) The tester keeps $R$, which may be entangled with all inputs.
				Counting from the top in each row, Alice's independent permutations
				route slots $(2,3,2)$ to $\mathcal M$ (orange). The blue boxes
				implement $\mathcal W^{\otimes 3}$. Bob restores the output order.
				The tester compares the average output $\mathbb E_{\mathbf u}
				\tau^{\mathbf u}_{RB^r}$ with the ideal output on $RB^r$.
				(b) Fix $\mathbf u$ (rings) and draw $\mathbf v$ (dots) uniformly.
				If they agree in $h\leq1$ rows, tracing out the outputs gives
				$H_{\mathbf u,\mathbf v}=0$ with all input indices retained.
				(c) Only the ten points on the three lines through $\mathbf u$ can
				contribute. For fixed $k$, the $O(r^{-2})$ probability of two or
				more matches gives an $O(r^{-1})$ distance bound uniform over inputs.}
		\end{figure}

		Fix an input state $\psi_{RA^r}$. As shown in
		Fig.~\ref{fig:channel-proof}(a), Alice routes one slot from each
		row to $\mathcal M$ and Bob restores the output order, leaving
		$R$ untouched. If $\tau^{\mathbf u}_{RB^r}$ denotes the output for
		placement $\mathbf u$, discarding the placement label gives
		\[
		\mathbb E_{\mathbf u}\,\tau^{\mathbf u}_{RB^r}
		=(\mathrm{id}_R\otimes\mathcal T_r)(\psi_{RA^r}).
		\]
		We need to compare this average with the output of
		$\mathcal W^{\otimes r}$ uniformly in $\psi_{RA^r}$.
		Write $J_{\mathcal N}$ for the unnormalized Choi matrix of
		$\mathcal N:A\to B$, so $\Tr_B J_{\mathcal N}=I_A$.
		For channels $\mathcal A,\mathcal B:A\to B$, let $G=J_{\mathcal B}$
		and $\Delta=J_{\mathcal A}-G$. Assume $\supp J_{\mathcal A}\subseteq
		\supp G$ and take inverses on the support. The divergence can then be expressed as~\cite[Theorem~1]{HayashiRLD}
		\[
		Q_2(\mathcal A\Vert\mathcal B)
		=1+\bigl\|\Tr_B(\Delta G^{-1}\Delta)\bigr\|_\infty .
		\]
		This is also the same as the Choi formula of Fang and Fawzi~\cite[Theorem~3, Eq.~(14)]{FangFawziGeometric}, since the Petz and geometric R\'enyi divergences coincide at order two. 
		We use it to bound the squared distance by a quadratic expression
		in $\Delta$,
		\begin{equation}
			P_{\rm ch}(\mathcal A,\mathcal B)^2
			\le 1-\frac{1}{Q_2(\mathcal A\Vert\mathcal B)}
			\le\bigl\|\Tr_B(\Delta G^{-1}\Delta)\bigr\|_\infty .
			\label{eq:ch-second}
		\end{equation}
		Write $D(\tau\Vert\sigma)=\Tr[\tau(\log\tau-\log\sigma)]$ for the
		quantum relative entropy when $\supp\tau\subseteq\supp\sigma$,
		and $D(\tau\Vert\sigma)=+\infty$ otherwise.
		For the outputs $\tau,\sigma$ of a common pure test input $\psi_{RA}$,
		$-\log F(\tau,\sigma)\le D(\tau\Vert\sigma)
		\le D_2(\tau\Vert\sigma)$~\cite{MDSFT,FangFawziGeometric}.
		The last term is at most $\log Q_2(\mathcal A\Vert\mathcal B)$
		for every such input. Since $P^2=1-F$, taking the maximum of the
		squared distance proves the first inequality.
		The second follows from the Choi formula and $1-1/x\le x-1$ for $x\ge1$.

		Now put $G_i=J_{\mathcal N_i}$, $G=J_{\mathcal W}=\bigotimes_iG_i$,
		and $\Delta=J_{\mathcal M}-G$. The marginal conditions give
		\[
		\Tr_{B_{\ne i}}J_{\mathcal M}=G_i\otimes I_{A_{\ne i}},
		\qquad \Tr_{B_{\ne i}}\Delta=0,
		\]
		with \emph{all inputs retained}. For example, when $k=2$ the
		Choi form of Eq.~\eqref{eq:channel-marginals} is
		\[
		\Tr_{B_2}J_{\mathcal M}=G_1\otimes I_{A_2},\qquad
		\Tr_{B_1}J_{\mathcal M}=I_{A_1}\otimes G_2 .
		\]
		These are also the two partial traces of $G_1\otimes G_2$.
		For general $k$, tracing out $A_{\ne i}$ as well shows that the
		normalized Choi state $J_{\mathcal M}/\dim A$ has marginals
		$G_i/\dim A_i$. The support argument of Lemma~\ref{lem:split}
		therefore gives $\supp J_{\mathcal M}\subseteq\supp G$.
		
		A placement $\mathbf u=(u_1,\ldots,u_k)$ selects one of the $r$
		positions in each row. Let $\Delta_{\mathbf u}$ be $\Delta$ on the
		selected positions tensored with $G_i$ at every unused position of
		row $i$. Each $\Delta_{\mathbf u}$ is supported on
		$\supp(G^{\otimes r})$, and
		$J_{\mathcal T_r}-G^{\otimes r}=\mathbb E_{\mathbf u}\Delta_{\mathbf u}$.
		For independent uniform placements $\mathbf u,\mathbf v$, the operator
		inside the norm in Eq.~\eqref{eq:ch-second}, applied to
		$\mathcal T_r$ and $\mathcal W^{\otimes r}$, is the average of
		\begin{equation}
			H_{\mathbf u,\mathbf v}
			:=\Tr_{B^r}\!\left[\Delta_{\mathbf u}(G^{-1})^{\otimes r}\Delta_{\mathbf v}\right].
			\label{eq:ch-var}
		\end{equation}
		We adapt the $L_2$ orthogonality argument of Berta, Cheng, and
		Gao~\cite[proof of Lemma~3.10]{BCG}, keeping the input registers
		when tracing out the outputs.
		
		At a position selected only by $\mathbf u$, the factor $G_i$ in
		$\Delta_{\mathbf v}$ cancels the corresponding $G_i^{-1}$ on
		the support of $\Delta_{\mathbf u}$. We may trace out that output
		first, since no other factor acts on it after cancellation.
		Repeating this at each such position leaves, in the copy of
		$\Delta$ belonging to $\mathbf u$, only the outputs on which the
		placements agree. Let $h=|\{i:u_i=v_i\}|$ count these matching rows,
		marked by a dot inside a ring in Fig.~\ref{fig:channel-proof}(b).
		For $h=0$ the trace vanishes by
		$\Tr_B\Delta=0$. For $h=1$ it vanishes by the marginal identity
		for the sole remaining output. Thus
		\[
		H_{\mathbf u,\mathbf v}=0
		\qquad\text{whenever}\qquad
		h\le1 .
		\]
		For $k=2$, this cancels every off-diagonal term, even when the placements share one position.

		Set $a=\|\Tr_B(\Delta G^{-1}\Delta)\|_\infty$.
		Every diagonal term satisfies $H_{\mathbf u,\mathbf u}\le aI_{A^r}$ because unused positions contribute identities. For any two placements,
		\[
		\begin{pmatrix}
			H_{\mathbf u,\mathbf u}&H_{\mathbf u,\mathbf v}\\
			H_{\mathbf v,\mathbf u}&H_{\mathbf v,\mathbf v}
		\end{pmatrix}\ge0 .
		\]
		Indeed this is the partial trace of the Gram matrix of
		$(G^{-1/2})^{\otimes r}\Delta_{\mathbf u}$ and
		$(G^{-1/2})^{\otimes r}\Delta_{\mathbf v}$.
		Testing on two unit vectors gives
		$|\langle x|H_{\mathbf u,\mathbf v}|y\rangle|^2
		\le\langle x|H_{\mathbf u,\mathbf u}|x\rangle
		\langle y|H_{\mathbf v,\mathbf v}|y\rangle\le a^2$.
		Hence $\|H_{\mathbf u,\mathbf v}\|_\infty\le a$.
		For fixed $\mathbf u$, Fig.~\ref{fig:channel-proof}(c) shows the
		placements $\mathbf v$ with $h\ge2$ when $k=3$ and $r=4$.
		Each line fixes two coordinates. The three lines meet at $\mathbf u$,
		so only $1+3(4-1)=10$ of the $64$ placements can contribute.
		In general, the probability of agreement in any specified pair
		of rows is $1/r^2$. A union bound and Eq.~\eqref{eq:ch-second} yield
		\[
		P_{\rm ch}(\mathcal T_r,\mathcal W^{\otimes r})^2
		\le \|\mathbb E_{\mathbf u,\mathbf v}H_{\mathbf u,\mathbf v}\|_\infty
		\le a\Pr(h\ge2)\le \binom{k}{2}\frac{a}{r^2}.
		\]
		By the Choi identity above, $Q_2(\mathcal M\Vert\mathcal W)=1+a$.
		The claim follows since $a\le Q_2(\mathcal M\Vert\mathcal W)$.
	\end{proof}
	
	\subsection{Proof of the channel cost inequality}
	
	As in the case of bipartite states~\cite{HHT}, the parallel
	entanglement cost of a quantum channel can also be characterized by its regularized entanglement of formation~\cite[Theorem~12]{BBCW}, namely
	\begin{equation}
		\EC^\parallel(\mathcal N)
		=\lim_{m\to\infty}\frac{\EF^{\rm ch}(\mathcal N^{\otimes m})}{m},
		\qquad
		\EF^{\rm ch}(\mathcal N)
		:=\max_{\psi_{RA}}\EF\bigl((\mathrm{id}_R\otimes\mathcal N)(\psi)\bigr).
		\label{eq:bbcwch}
	\end{equation}
	For $\mathcal N\colon A\to B$ the input $\psi$ is pure with $R\simeq A$
	and formation is evaluated across $R:B$. The maximum for $m$ uses
	includes inputs entangled across all uses. The uniform estimate of
	Lemma~\ref{lem:ch-split} lets us apply Lemma~\ref{lem:tail} before
	taking this maximum.
	
	\begin{proof}[Proof of Theorem~\ref{thm:channel}]
		Fix an integer $q\ge2$, put $N=qn$ and $m=(q-1)n$, and define
		\[
		\mathcal T^{(j)}:=\mathfrak S_N
		(\mathcal W^{\otimes(N-j)}\otimes\mathcal M^{\otimes j}),
		\qquad 0\le j\le n .
		\]
		Set $r=N-j+1$ for $1\le j\le n$.
		As in Eq.~\eqref{eq:adjacent}, the final shuffle
		absorbs a preliminary shuffle of the first $r$
		positions in each row. This remains true for channels,
		since the corresponding inverse permutations on the
		outputs compose in reverse order. Consequently,
		\[
		\begin{aligned}
			\mathcal T^{(j-1)}
			&=\mathfrak S_N\bigl(
			\mathcal W^{\otimes r}\otimes
			\mathcal M^{\otimes(j-1)}\bigr),\\
			\mathcal T^{(j)}
			&=\mathfrak S_N\bigl(
			\mathcal T_r\otimes
			\mathcal M^{\otimes(j-1)}\bigr).
		\end{aligned}
		\]
		It follows that
		\[
		\begin{aligned}
			P_{\rm ch}(\mathcal T^{(j-1)},\mathcal T^{(j)})&\overset{\mathrm{(i)}}{\le}
			P_{\rm ch}\bigl(
			\mathcal W^{\otimes r}\otimes\mathcal M^{\otimes(j-1)},
			\mathcal T_r\otimes\mathcal M^{\otimes(j-1)}
			\bigr)\\
			&\overset{\mathrm{(ii)}}{=}
			P_{\rm ch}(\mathcal W^{\otimes r},\mathcal T_r)\\
			&\overset{\mathrm{(iii)}}{\le}
			\frac{\sqrt{\binom{k}{2}
					Q_2(\mathcal M\Vert\mathcal W)}}{N-j+1},
		\end{aligned}
		\]
		where (i) follows from contractivity under the final
		shuffle, (ii) from invariance under tensoring with a
		common auxiliary channel, and (iii) from
		Lemma~\ref{lem:ch-split} with $r=N-j+1$. The reference in Fig.~\ref{fig:channel-proof}(a) can include the
		inputs to all these remaining uses.
		Since $\mathcal T^{(0)}=\mathcal W^{\otimes N}$, the triangle
		inequality gives
		\begin{equation}
			P_{\rm ch}(\mathcal T^{(n)},\mathcal W^{\otimes N})
			\le\sum_{j=1}^n\frac{\sqrt{\binom{k}{2}Q_2(\mathcal M\Vert\mathcal W)}}{N-j+1}
			\le\frac{\sqrt{\binom{k}{2}Q_2(\mathcal M\Vert\mathcal W)}}{q-1}.
			\label{eq:ch-batch}
		\end{equation}
		Now choose rates $R_{\mathcal W}>\EC^\parallel(\mathcal W)$ and
		$R_{\mathcal M}>\EC^\parallel(\mathcal M)$. Simulate
		$\mathcal W^{\otimes m}$ and $\mathcal M^{\otimes n}$ separately
		at these rates, then apply $\mathfrak S_N$. Let $\delta_N$ be
		the sum of the two simulation errors in $P_{\rm ch}$. Both block
		lengths diverge at fixed $q$, so we can arrange $\delta_N\to0$.
		As in Eq.~\eqref{eq:actual}, each error enters once. Denote the
		simulated channel after the shuffle by $\widetilde{\mathcal T}^{(n)}$.
		The total Schmidt rank $M_N$ of the initial entanglement and the error
		$e_N:=P_{\rm ch}(\widetilde{\mathcal T}^{(n)},\mathcal W^{\otimes N})$
		then satisfy
		\begin{equation}
			\log M_N\le mR_{\mathcal W}+nR_{\mathcal M}+2,
			\qquad e_N\le\delta_N+
			\frac{\sqrt{\binom{k}{2}Q_2(\mathcal M\Vert\mathcal W)}}{q-1}.
			\label{eq:ch-budget}
		\end{equation}
		For any pure input $\psi_{RA^N}$ Alice can prepare $\psi$ locally
		and retain $R\simeq A^N$. The simulator thus prepares a state across
		$R:B^N$ within purified distance $e_N$ of the exact output.
		Lemma~\ref{lem:tail} with $d=\min\{\dim A,\dim B\}$ and $D=d^N$
		bounds the formation of that exact output uniformly in $\psi$.
		Maximizing over $\psi$ gives
		\begin{equation}
			\begin{aligned}
				\frac{\EF^{\rm ch}(\mathcal W^{\otimes N})}{N}
				&\le\frac{\log M_N+1}{N}+e_N^2\log d\\
				&\le\left(1-\frac1q\right)R_{\mathcal W}
				+\frac{R_{\mathcal M}}q+\frac3N\\
				&\quad+\left(\delta_N+
				\frac{\sqrt{\binom{k}{2}Q_2(\mathcal M\Vert\mathcal W)}}{q-1}
				\right)^2\log d .
			\end{aligned}
			\label{eq:ch-cost}
		\end{equation}
		First let $n\to\infty$ at fixed $q$ and fixed rates, applying
		Eq.~\eqref{eq:bbcwch} along $N=qn$. Then let the rates decrease
		to their respective costs. As in Eq.~\eqref{eq:comparison},
		we obtain
		\[
		\frac{\EC^\parallel(\mathcal W)-\EC^\parallel(\mathcal M)}q
		\le\frac{\binom{k}{2}Q_2(\mathcal M\Vert\mathcal W)\log d}
		{(q-1)^2}.
		\]
		Multiplying by $q$ and letting $q\to\infty$ proves the claim.
	\end{proof}
	
	For identical marginals Eq.~\eqref{eq:bbcwch} along multiples of
	$k$ gives $\EC^\parallel(\mathcal N^{\otimes k})=k\EC^\parallel(\mathcal N)$.
	Thus, a joint channel with $k$ identical marginal channels costs at
	least $k\EC^\parallel(\mathcal N)$, and the product attains this rate.
	
	\section{Strong converse exponent for state dilution}\label{sec:transfer}
	
	Theorem~\ref{thm:product} compares the costs of two state
	preparation tasks. Suppose that the supply of Bell pairs falls
	below even the cost of the product. How much can correlations
	slow the decay of the best achievable fidelity? For a state $\tau$ and integers $N,M\ge1$, put $F_\tau^*(N,M):=F_{\mathrm{dil}}(\tau^{\otimes N},M)$ as in Eq.~\eqref{eq:bd}. At rate $R\ge0$ the budget is $m_N=\lfloor NR\rfloor$ Bell pairs of total Schmidt rank
	$M_N=2^{m_N}$. The strong converse exponent of state dilution is given by
	\begin{equation}
		\Esc_\tau(R)=\lim_{N\to\infty}-\frac1N\log F_\tau^*(N,M_N).
		\label{eq:exponents}
	\end{equation}
	The limit exists because product preparations and $M_NM_L\le M_{N+L}$
	make the fidelity supermultiplicative. Rounding down to whole Bell
	pairs changes the Schmidt rank by at most a factor of two relative
	to $\lfloor 2^{NR}\rfloor$. By Eq.~\eqref{eq:bd}, doubling the
	rank at most doubles the fidelity, leaving the exponent unchanged.
	
	For each $0\le R<\EC(\tau)$, Schmitt~\cite[Theorem~3.1, Eq.~(46)]{Schmitt}
	proved that there is a $c>0$ such that, for all sufficiently large
	$N$, every output $\nu_N$ feasible at budget $M_N$ satisfies
	$\tfrac12\|\nu_N-\tau^{\otimes N}\|_1\ge1-e^{-cN}$.
	Since the trace distance is at most $P$~\cite{TCR}, we obtain
	$F_\tau^*(N,M_N)\le1-(1-e^{-cN})^2\le2e^{-cN}$.
	In particular, $\Esc_\tau(R)>0$. We compare the exponents of
	states with the same marginals.
	
	\begin{theorem}[Strong converse exponent]\label{thm:sc}
		Let $\rho$ be a state on $k\ge2$ pairs $X_i=A_iB_i$, and let
		$\omega=\bigotimes_{i=1}^k\rho_{X_i}$. Across the bipartition
		$A_1\cdots A_k:B_1\cdots B_k$, for every $R\ge0$,
		\begin{equation}
			\Esc_\rho(R)\ge\frac1k\,\Esc_\omega(R).
			\label{eq:sc}
		\end{equation}
		The factor $1/k$ is optimal.
	\end{theorem}
	
	An additive error bound such as Eq.~\eqref{eq:batch} can exceed the
	fidelity we are trying to estimate. We therefore use convex splitting
	to compare the probabilities of a single test. If the test accepts
	a pure state with probability $p$, it accepts the product of its
	marginals with probability at least $p^k$ up to a factor depending
	on their ranks. We will choose a purification for which this factor
	grows only polynomially in $N$.
	
	\subsection{From convex splitting to a test on the product state}
	
	\begin{lemma}[Testing a joint state and the product of its marginals]
		\label{lem:split-test}
		Let $v=|v\rangle\langle v|$ be a pure state on $k\ge2$ registers
		$Z_1,\ldots,Z_k$. Write $\Gamma_i=v_{Z_i}$,
		$\Gamma=\bigotimes_i\Gamma_i$, and
		$A=\sum_{i=2}^k\operatorname{rank}\Gamma_i$.
		For any effect $0\le Q\le I$, put $p=\Tr(Qv)$ and $b=\Tr(Q\Gamma)$.
		Then
		\begin{equation}
			b\ge\frac{p^k}{8(9A^2)^{k-1}}.
			\label{eq:test}
		\end{equation}
	\end{lemma}
	
	\begin{proof}
		Fix an integer $r\ge1$ and leave $Z_1$ untouched. For each $i=2,\ldots,k$, append $r-1$
		copies of $\Gamma_i$ to $Z_i$ and move the original register to a
		uniformly random position among the $r$ slots. Choose the positions
		independently. Denote the resulting state by $\Theta_r$ and set
		\[
		\Pi_r=\Gamma_1\otimes\bigotimes_{i=2}^k\Gamma_i^{\otimes r}.
		\]
		This multipartite placement construction appears e.g.\ in Berta, Cheng, and
		Gao~\cite{BCG}. We estimate its purified distance by repeated use
		of Lemma~\ref{lem:split}.
		
		Let $\mathcal H_i$ be the hiding map just described and let
		$\mathcal D_i$ discard $Z_i$ and prepare $\Gamma_i^{\otimes r}$.
		Replacing $\mathcal H_i$ by $\mathcal D_i$ one row at a time takes
		$\Theta_r$ to $\Pi_r$. In two successive states, all maps on the
		other rows coincide. By contractivity we may omit them when
		upper bounding the distance. Thus
		\begin{equation}
			P(\Theta_r,\Pi_r)\le
			\sum_{i=2}^k P\bigl((\mathcal H_i\otimes\mathrm{id})(v),
			(\mathcal D_i\otimes\mathrm{id})(v)\bigr).
			\label{eq:row-hybrid}
		\end{equation}
		The reference in the $i$th term is the \emph{joint} system
		$Z_{\ne i}:=\bigotimes_{j\ne i}Z_j$ with marginal $v_{Z_{\ne i}}$.
		Across $Z_i:Z_{\ne i}$,
		let $\lambda_1,\ldots,\lambda_{s_i}$ be the nonzero squared Schmidt
		coefficients, where $s_i=\operatorname{rank}\Gamma_i$. Then
		\[
		\widetilde Q_2(v\Vert v_{Z_{\ne i}}\otimes\Gamma_i)
		=\left(\sum_{a=1}^{s_i}\lambda_a
		(\lambda_a^2)^{-1/2}\right)^2=s_i^2 .
		\]
		In Fig.~\ref{fig:product-proof}(a) both ends of the pair were
		randomized. Here the reference $X=Z_{\ne i}$ is fixed and only
		$Y=Z_i$ is hidden among $r$ positions. Using the first inequality
		in Eq.~\eqref{eq:split} with the value $s_i^2$ just computed
		and summing in Eq.~\eqref{eq:row-hybrid} gives
		\begin{equation}
			P(\Theta_r,\Pi_r)
			\le \sum_{i=2}^k \frac{\sqrt{s_i^2-1}}{\sqrt r}
			\le \sum_{i=2}^k \frac{s_i}{\sqrt r}
			=\frac{A}{\sqrt r}.
			\label{eq:row-split}
		\end{equation}
		
		For each $\mathbf u=(u_2,\ldots,u_k)\in\{1,\ldots,r\}^{k-1}$,
		let $Q_{\mathbf u}$ act as $Q$ on $Z_1$ and the selected slots, and
		as the identity elsewhere. Extend $\Theta_r$ by keeping a classical
		record of the placement $\mathbf u$, as in the convex-split protocol
		of Ref.~\cite{ADJ}. By the extension property of
		purified distance~\cite[Corollary~9]{TCR}, there is an extension of
		$\Pi_r$ to the same registers such that the distance between the
		two extensions is $P(\Theta_r,\Pi_r)$.
		
		On either extension, read the record and apply $Q_{\mathbf u}$.
		For the extension of $\Theta_r$ the acceptance probability is $p$,
		since the selected registers are in state $v$ for each placement.
		For the extension of $\Pi_r$, the subnormalized states conditioned
		on the record sum to $\Pi_r$, so each is bounded above by $\Pi_r$.
		Since the selected registers of $\Pi_r$ have state $\Gamma$ for
		every placement, the acceptance probability is at most
		\[
		\sum_{\mathbf u}\Tr(Q_{\mathbf u}\Pi_r)=r^{k-1}b.
		\]
		For a binary measurement, write the two acceptance probabilities
		as $a=\sin^2\alpha$ and $a'=\sin^2\beta$, with
		$\alpha,\beta\in[0,\pi/2]$. The purified distance between the
		outcome distributions is $|\sin(\alpha-\beta)|$, and
		\[
		|\sqrt a-\sqrt{a'}|
		=2\left|\sin\frac{\alpha-\beta}{2}\right|\cos\frac{\alpha+\beta}{2}
		\le |\sin(\alpha-\beta)|.
		\]
		Applying this bound to the two extensions and using contractivity
		under measurement together with Eq.~\eqref{eq:row-split} gives
		\begin{equation}
			\sqrt p\le r^{(k-1)/2}\sqrt b+\frac A{\sqrt r}.
			\label{eq:test-choice}
		\end{equation}
		For $p=0$ the bound is $b\ge0$. Otherwise take
		$r=\lceil 8A^2/p\rceil\le9A^2/p$. The last term in
		Eq.~\eqref{eq:test-choice} is at most $\sqrt{p/8}$, so
		$r^{(k-1)/2}\sqrt b\ge\sqrt p-\sqrt{p/8}\ge\sqrt{p/8}$.
		Hence $b\ge p/(8r^{k-1})$, proving Eq.~\eqref{eq:test}.
	\end{proof}
	
	The auxiliary registers and the test are used only to compare two
	probabilities. Even when $r$ grows exponentially, neither preparation
	protocol needs to supply any of these registers.
	
	\subsection{Proof of the exponent inequality}
	
	\begin{proof}[Proof of Theorem~\ref{thm:sc}]
		Fix a block length $N$ and a Schmidt rank $M$. We will show that
		\begin{equation}
			F_\omega^*(N,M)\ge\frac{F_\rho^*(N,M)^k}{p_k(N)}
			\label{eq:transfer}
		\end{equation}
		for a polynomial $p_k$ depending only on $k$ and the local dimensions.
		
		Independently shuffle the $N$ sites in each row of $\rho^{\otimes N}$,
		using the same permutation on Alice's and Bob's halves of that row.
		Denote the resulting state by $\sigma$. Each row retains its
		marginal $\rho_{X_i}^{\otimes N}$, so the product of the row
		marginals is $\omega^{\otimes N}$. Apply the same LOCC shuffle
		to an optimal preparation of $\rho^{\otimes N}$ and call the output
		$\nu$. Monotonicity of fidelity gives
		\[
		F(\nu,\sigma)\ge F_\rho^*(N,M).
		\]
		Let $|v\rangle$ be the canonical purification obtained by vectorizing
		$\sqrt\sigma$. Group each row with its purifying copy into
		$Z_i=(X_i\otimes X_i')^{\otimes N}$ and write
		$\Gamma_i=v_{Z_i}$ for the marginal of $v=|v\rangle\langle v|$.
		Since $\sqrt\sigma$ commutes with
		every row permutation and permutation matrices are real,
		$|v\rangle$ is invariant under simultaneous permutations of the
		sites in each row and its copy. Thus the $N$ doubled sites in row
		$i$ lie in the symmetric subspace of $(X_i\otimes X_i')^{\otimes N}$
		with $X_i'\simeq X_i$. For $d_i=\dim X_i$ this gives
		\begin{equation}
			\operatorname{rank}\Gamma_i
			\le\dim\operatorname{Sym}^N(X_i\otimes X_i')
			=\binom{N+d_i^2-1}{d_i^2-1}=:D_i(N).
			\label{eq:rank-bound}
		\end{equation}
		The physical row can have exponential rank. Including its purifying
		copy makes the rank polynomial.
		
		By Uhlmann's theorem~\cite{Uhlmann}, $\nu$ admits a purification
		$|w\rangle$ such that $|\langle w|v\rangle|^2=F(\nu,\sigma)$.
		Use the test $Q=|w\rangle\langle w|$ in Lemma~\ref{lem:split-test}.
		On the joint purification, it accepts with probability
		\[
		p=F(\nu,\sigma)\ge F_\rho^*(N,M).
		\]
		On the product $\Gamma=\bigotimes_i\Gamma_i$ it accepts with probability
		\begin{equation}
			b=\langle w|\Gamma|w\rangle
			\le F(\nu,\omega^{\otimes N})\le F_\omega^*(N,M).
			\label{eq:prod-prob}
		\end{equation}
		For the first inequality, $b=F(|w\rangle\langle w|,\Gamma)$,
		and tracing out the purifying copies takes the two states to
		$\nu$ and $\omega^{\otimes N}$, respectively. The second inequality
		holds because $\nu$ is feasible at budget $M$.
		
		Put $A_N=\sum_{i=2}^kD_i(N)$. Lemma~\ref{lem:split-test} and
		Eq.~\eqref{eq:rank-bound} give
		\[
		F_\omega^*(N,M)\ge b\ge\frac{p^k}{8(9A_N^2)^{k-1}}
		\ge\frac{F_\rho^*(N,M)^k}{p_k(N)},
		\qquad p_k(N)=8(9A_N^2)^{k-1}.
		\]
		Set $M=M_N$ in Eq.~\eqref{eq:transfer}, take $-N^{-1}\log$ and
		let $N\to\infty$ at fixed $k$. Since $\log p_k(N)/N\to0$,
		we obtain $\Esc_\omega(R)\le k\Esc_\rho(R)$.
		Section~\ref{sec:sharp} establishes optimality of the factor $1/k$.
	\end{proof}
	
	The finite-block bound~\eqref{eq:transfer} also holds with
	$F_\rho^*(N,M)$ replaced by $F_{\mathrm{dil}}(\eta,M)$ for any joint
	state $\eta$ satisfying $\eta_{X_i^N}=\rho_{X_i}^{\otimes N}$ for
	every $i$. The shuffle still produces a joint state invariant
	under independent row permutations and preserves these row marginals.
	
	\subsection{Sharpness and reliability for a binary mixture}\label{sec:sharp}
	
	On a pair of qutrits, a fair bit selects either a Bell state
	$\tau_1=\Phi_2$ on levels $0,1$ or the product state
	$\tau_0=|22\rangle\langle22|$. Using the same bit for all $k$
	pairs or independent bits gives, respectively,
	\[
	\rho=\tfrac12(\tau_0^{\otimes k}+\tau_1^{\otimes k}),\qquad
	\omega=\left(\tfrac12(\tau_0+\tau_1)\right)^{\otimes k}.
	\]
	The bit is locally readable without disturbing either state.
	Conditioned on the bits, the block contains $L$ Bell pairs and
	local pure states. Hence, for either target $\tau$,
	\begin{equation}
		F_\tau^*(N,M_N)=\mathbb E\min\{1,2^{m_N-L}\},\qquad
		L\ \overset{\mathrm d}{=}
		\begin{cases}
			kJ_N & \text{for }\rho,\\
			J_{kN} & \text{for }\omega,
		\end{cases}
		\label{eq:binary}
	\end{equation}
	where $J_n\sim\operatorname{Bin}(n,1/2)$. Indeed, Eq.~\eqref{eq:bd}
	gives the conditional fidelity from the $2^L$ equal Schmidt weights.
	The local flags rule~\cite{Vidal,Flags} is particularly simple here.
	The branches have orthogonal supports on both sides, so the
	Schmidt weights of any superposition are the union of the branch
	weights scaled by the squared amplitudes. Its largest $M_N$ weights
	sum to at most the corresponding weighted average of the branch
	sums. Averaging over any decomposition recovers the original
	branch probabilities, and the branch decomposition attains the bound.
	Since $L/N\to k/2$
	in probability, Eq.~\eqref{eq:binary} tends to one for $R>k/2$
	and to zero for $R<k/2$. Thus both costs equal $k/2$.
	
	\emph{Below cost.}
	Set $R=k/3$ and take $N$ divisible by three. For $\rho$, every
	block with $J_N=N/3$ fits the budget. For $\omega$, bound the
	minimum in Eq.~\eqref{eq:binary} by its second argument. Thus
	\[
	\begin{aligned}
		F_\rho^*(N,M_N)&\ge\Pr(J_N=N/3)=2^{-N[c+o(1)]},\\
		F_\omega^*(N,M_N)&\le 2^{kN/3}\mathbb E\,2^{-J_{kN}}
		=2^{kN/3}(3/4)^{kN}=2^{-kNc},
	\end{aligned}
	\]
	where $c=1-h_2(1/3)>0$ and the probability estimate follows from
	Stirling's formula. Since the limits exist, Eq.~\eqref{eq:sc} gives
	$c\ge\Esc_\rho(R)\ge\Esc_\omega(R)/k\ge c$. This proves sharpness.
	
	\emph{Above cost.}
	Matsumoto studied the infidelity exponent for approximate
	clones~\cite[Theorem~12, Eq.~(16)]{Matsumoto}. For an arbitrary
	state $\tau$, we define the \emph{reliability function} by
	\[
	\Erel_\tau(R)=\liminf_{N\to\infty}
	-\frac1N\log[1-F_\tau^*(N,M_N)],\qquad -\log 0=+\infty .
	\]
	For $k=2$, we can also use opposite bits, giving
	$\sigma=(\tau_0\otimes\tau_1+\tau_1\otimes\tau_0)/2$.
	For $\sigma$, every branch contains exactly $L=N$ Bell pairs.
	The same argument as in Eq.~\eqref{eq:binary} gives
	$F_\sigma^*(N,M_N)=\min\{1,2^{m_N-N}\}$. Thus, all three states
	have the same two marginals and cost one ebit per copy.
	For $1<R<2$ their reliabilities satisfy
	\begin{equation}
		\Erel_\rho(R)=1-h_2(R/2)
		<\Erel_\omega(R)=2[1-h_2(R/2)]
		<\Erel_\sigma(R)=+\infty .
		\label{eq:no-rel-order}
	\end{equation}
	Indeed, Eq.~\eqref{eq:binary} bounds the infidelity between
	$\Pr(L>m_N)/2$ and $\Pr(L>m_N)$. For $\rho$ and $\omega$ the two
	binomial upper tails start at the same limiting fraction $R/2>1/2$
	of $N$ and $2N$ trials, respectively. Each tail differs from its
	largest term by at most a factor $2N+1$, so Stirling's formula
	gives the two finite exponents. For $\sigma$ the infidelity vanishes identically in this rate range. Thus, the product can be either more
	or less reliable than a joint state with the same marginals.
	
	\section{Applications}\label{sec:applications}
	
	\subsection{Broadcast regularization for states and channels}
	\label{sec:broadcast}
	
	\emph{States.}
	Piani, Christandl, Mora, and Horodecki~\cite{Piani} call a joint
	state an $n$-fold broadcast copy of $\sigma_{AB}$ if each pair
	has marginal $\sigma_{AB}$. Write
	\begin{equation}
		\mathcal B_n(\sigma)
		:=\{\tau_{A^nB^n}:\tau_{A_iB_i}=\sigma_{AB}
		\text{ for all }i\}.
		\label{eq:brset}
	\end{equation}
	To study the quantumness of correlations, they minimized the
	mutual information across $A^n:B^n$ and introduced its broadcast
	regularization,
	\begin{equation}
		(I_b)_n(\sigma):=\min_{\tau\in\mathcal B_n(\sigma)}
		I(A^n{:}B^n)_\tau,\qquad
		I_b^{(\infty)}(\sigma):=\lim_{n\to\infty}\frac{(I_b)_n(\sigma)}n,
		\label{eq:broadcast-mi}
	\end{equation}
	where $I(A{:}B)_\sigma=S(\sigma_A)+S(\sigma_B)-S(\sigma_{AB})$.
	The same prescription applies to other functions of a state~\cite[Note~24]{Piani}. Here we minimize the entanglement of formation,
	\begin{equation}
		B_n(\sigma):=\min_{\tau\in\mathcal B_n(\sigma)}\EF(\tau).
		\label{eq:broadcast-def}
	\end{equation}
	
	\emph{Channels.}
	For a channel $\mathcal N:A\to B$, the analogous constraint
	fixes the map from each input $A_i$ to its own output $B_i$.
	As in Sec.~\ref{sec:channel}, the subscript $\ne i$ denotes
	all registers of the indicated type except the $i$th.
	Let $\mathfrak J_n(\mathcal N)$ consist of the channels
	$\mathcal M:A^n\to B^n$ satisfying
	\begin{equation}
		\Tr_{B_{\ne i}}\circ\mathcal M
		=\mathcal N\circ\Tr_{A_{\ne i}},\qquad i=1,\ldots,n.
		\label{eq:record-marginals}
	\end{equation}
	Using the channel entanglement of formation in Eq.~\eqref{eq:bbcwch}, define
	\begin{equation}
		B_n^{\rm ch}(\mathcal N)
		:=\min_{\mathcal M\in\mathfrak J_n(\mathcal N)}
		\EF^{\rm ch}(\mathcal M).
		\label{eq:channel-broadcast-def}
	\end{equation}
	Both sets are compact and contain the corresponding product.
	The minima exist by continuity of $\EF$ and of $\EF^{\rm ch}$,
	which in Eq.~\eqref{eq:bbcwch} is a maximum over a fixed compact
	set of inputs. We next show that, in either case, the saving per copy
	over the product vanishes as $n\to\infty$.
	
	\begin{corollary}[Broadcast regularization]\label{cor:broadcast}
		For every bipartite state $\sigma$, every channel $\mathcal N$,
		and every $n\ge1$,
		\begin{align}
			\EC(\sigma)
			&\le\frac{B_n(\sigma)}n
			\le\frac{\EF(\sigma^{\otimes n})}n,
			\label{eq:broadcast-bounds}\\
			\EC^\parallel(\mathcal N)
			&\le\frac{B_n^{\rm ch}(\mathcal N)}n
			\le\frac{\EF^{\rm ch}(\mathcal N^{\otimes n})}n.
			\label{eq:channel-broadcast-bounds}
		\end{align}
		Consequently, the broadcast and ordinary regularizations agree,
		\begin{align}
			\lim_{n\to\infty}\frac{B_n(\sigma)}n
			&=\EC(\sigma),
			\label{eq:broadcast}\\
			\lim_{n\to\infty}\frac{B_n^{\rm ch}(\mathcal N)}n
			&=\EC^\parallel(\mathcal N).
			\label{eq:channel-broadcast}
		\end{align}
		The identity in Eq.~\eqref{eq:broadcast} for all states is equivalent
		to Theorem~\ref{thm:product}, and the identity in Eq.~\eqref{eq:channel-broadcast} for all channels is equivalent to Theorem~\ref{thm:channel}.
	\end{corollary}
	
\begin{figure}[t]
		\centering
		\includegraphics[width=\linewidth]{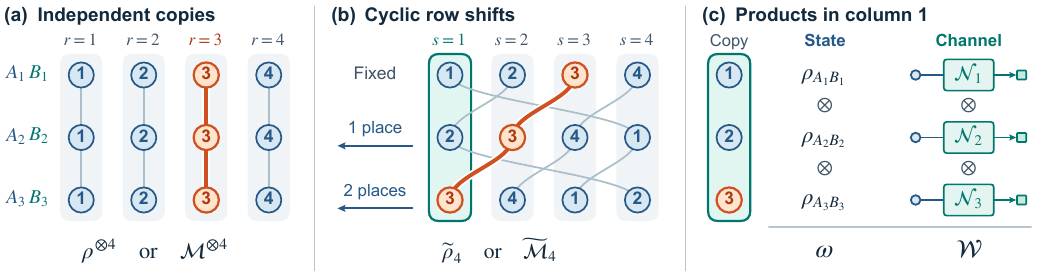}
		\caption{\label{fig:cyclic-regrouping}%
			Cyclic regrouping for states and channels ($k=3$, $m=4$).
			(a) Each column is an independent copy. A node represents 
			a pair $A_jB_j$ or a port $A_j\to B_j$. Numbers and links
			identify the original copies.
			(b) Row $j$ shifts left by $j-1$ places, cyclically.
			(c) Column $1$ (green) draws from copies $1$, $2$, and $3$.
			Each column has a marginal state $\omega$ or a marginal channel
			$\mathcal W$. Different columns may remain correlated.}
	\end{figure}

	\begin{proof}
		Fix $\tau\in\mathcal B_n(\sigma)$ and
		$\mathcal M\in\mathfrak J_n(\mathcal N)$. We have
		\begin{align}
			\EF(\tau)&\overset{\mathrm{(i)}}{\ge}\EC(\tau)
			\overset{\mathrm{(ii)}}{\ge}\EC(\sigma^{\otimes n})=n\EC(\sigma),\\
			\EF^{\rm ch}(\mathcal M)
			&\overset{\mathrm{(i)}}{\ge}\EC^\parallel(\mathcal M)
			\overset{\mathrm{(ii)}}{\ge}\EC^\parallel(\mathcal N^{\otimes n})
			=n\EC^\parallel(\mathcal N).
		\end{align}
		In (i) we used the regularization formula for states~\cite{HHT}
		and the bound of Berta \emph{et al.}~\cite[Lemma~14]{BBCW} for
		channels. In (ii) we applied Eq.~\eqref{eq:product-k} and
		Theorem~\ref{thm:channel}, respectively. The last equality in
		each line is weak additivity. Minimizing gives the lower bounds.
		The products give the upper bounds, which converge to the
		respective costs by ordinary regularization~\cite{HHT,BBCW}.
		
		For the converse, assume Eq.~\eqref{eq:broadcast} for all states
		or Eq.~\eqref{eq:channel-broadcast} for all channels. We give
		the two arguments together. In the proof of
		Theorem~\ref{thm:product} we shuffled the rows to approximate
		a product on the entire block. Here, we only need a product
		within each column. A fixed permutation suffices. Fix a state $\rho$ on $k$ pairs $A_jB_j$ or a channel
		$\mathcal M$ with $k$ marginal channels $\mathcal N_j:A_j\to B_j$.
		Write $\omega=\bigotimes_{j=1}^k\rho_{A_jB_j}$ and
		$\mathcal W=\bigotimes_{j=1}^k\mathcal N_j$. Arrange $m\ge k$
		independent copies in columns [Fig.~\ref{fig:cyclic-regrouping}(a)].
		Label the registers of row $j$ in copy $r$ by $A_{j,r},B_{j,r}$.
		Shift row $j$ to the left by $j-1$ places, wrapping around
		at the edge of the array [Fig.~\ref{fig:cyclic-regrouping}(b)].
		Column $s$ now consists of
		\begin{equation}
			\widetilde A_s=\bigotimes_{j=1}^k A_{j,s+j-1},
			\qquad
			\widetilde B_s=\bigotimes_{j=1}^k B_{j,s+j-1},
			\label{eq:broadcast-regroup}
		\end{equation}
		with copy indices read cyclically in $\{1,\ldots,m\}$.
		For states, Alice and Bob apply the same shifts to their
		respective registers. For channels, Alice routes input $j$
		of column $s$ to port $j$ of copy $s+j-1$, and Bob returns
		the corresponding output to column $s$.
		
		Since $m\ge k$, the $k$ copy indices in each column are distinct.
		The regrouped state $\widetilde\rho_m$ and channel
		$\widetilde{\mathcal M}_m$ thus have the product marginals
		in Fig.~\ref{fig:cyclic-regrouping}(c),
		\begin{align}
			(\widetilde\rho_m)_{\widetilde A_s\widetilde B_s}
			&=\omega,
			\label{eq:broadcast-regroup-state}\\
			\Tr_{\widetilde B_{\ne s}}\circ\widetilde{\mathcal M}_m
			&=\mathcal W\circ\Tr_{\widetilde A_{\ne s}}.
			\label{eq:broadcast-regroup-channel}
		\end{align}
		Indeed, tracing out all outputs except $\widetilde B_s$ retains
		one port from each of $k$ distinct copies of $\mathcal M$.
		For $r=s+j-1$ (read cyclically), copy $r$ contributes
		$\mathcal N_j\circ\Tr_{A_{\ne j,r}}$, where
		$A_{\ne j,r}=\bigotimes_{i\ne j}A_{i,r}$. Each unused copy
		contributes a full trace. Tensoring these maps gives
		Eq.~\eqref{eq:broadcast-regroup-channel} even for
		inputs entangled across ports.
		
		These realizations are feasible for $B_m(\omega)$ and
		$B_m^{\rm ch}(\mathcal W)$, respectively. Local unitaries preserve
		$\EF$, and input and output unitaries preserve $\EF^{\rm ch}$.
		Hence
		\begin{align}
			B_m(\omega)
			&\le\EF(\widetilde\rho_m)=\EF(\rho^{\otimes m}),
			\label{eq:broadcast-reverse}\\
			B_m^{\rm ch}(\mathcal W)
			&\le\EF^{\rm ch}(\widetilde{\mathcal M}_m)
			=\EF^{\rm ch}(\mathcal M^{\otimes m}).
			\label{eq:record-reverse}
		\end{align}
		Divide by $m$ and let $m\to\infty$ at fixed $k$. In the first
		line Eq.~\eqref{eq:broadcast} and ordinary regularization give
		$\EC(\omega)\le\EC(\rho)$, which for $k=2$ is
		Theorem~\ref{thm:product}. In the second line
		Eqs.~\eqref{eq:channel-broadcast} and~\eqref{eq:bbcwch} give
		$\EC^\parallel(\mathcal W)\le\EC^\parallel(\mathcal M)$,
		as claimed in Theorem~\ref{thm:channel}.
	\end{proof}

	\emph{Prescribing only the mean marginal.}
	The bound $\EC(\tau)\ge n\EC(\sigma)$ for identical marginals
	was also obtained in Refs.~\cite{Schmitt,MRS,ParentinGanardi,WyderkaEtAl}.
	For the application to classical communication we will need the
	corresponding bound for the mean
	$\bar\tau=n^{-1}\sum_i\tau_{A_iB_i}$. We use the symmetrization
	of Schmitt~\cite[after Eq.~(3)]{Schmitt}, Mazzola, Renner, and
	Sutter~\cite[Corollary~3.5]{MRS}, and Wyderka \emph{et al.}~\cite[Eq.~(22)]{WyderkaEtAl}.
	Alice and Bob apply the same uniformly random permutation to
	their respective registers and discard its label. Every pair
	of the resulting state $\tau'$ has marginal $\bar\tau$. Since
	this operation is LOCC, we obtain
	\begin{equation}
		\EF(\tau)\ge\EC(\tau)\ge\EC(\tau')
		\ge\EC(\bar\tau^{\otimes n})=n\EC(\bar\tau).
		\label{eq:mean}
	\end{equation}
	This symmetrization cannot increase $\EF$. Thus every state
	with mean marginal $\sigma$ gives a feasible broadcast copy
	at no greater cost. Conversely, every broadcast copy has mean
	marginal $\sigma$. It follows that
	\begin{equation}
		\min_{\tau:\,\bar\tau=\sigma}\EF(\tau)=B_n(\sigma),
		\qquad
		\min_{\tau:\,\bar\tau=\sigma}\EC(\tau)=n\EC(\sigma),
		\label{eq:broadcast-cost}
	\end{equation}
	where $\sigma^{\otimes n}$ attains the second minimum.
	Mazzola, Renner, and Sutter~\cite[Theorem~3.1]{MRS} obtain the
	same asymptotic rate by minimizing the local entropy
	$S(\tau_{A^n})$ over $\mathcal B_n(\sigma)$ and taking the limit
	per pair. They call this quantity replica entanglement.
	
	\subsection{Quantum communication with a complete measurement record}
	\label{sec:record}
	
	We now give $B_n^{\rm ch}(\mathcal N)$ an operational
	interpretation. Alice wants to send quantum information to
	Bob through an $n$-port device. They know that each port
	implements $\mathcal N$, but the joint channel
	$\mathcal M\in\mathfrak J_n(\mathcal N)$ is unknown.
	In addition to the quantum output, Bob receives the
	outcome $X$ of a measurement on the environment. We call the
	record \emph{complete} if each outcome $x$ corresponds to a
	single Kraus operator $K_x$. The channel to Bob is then the
	\emph{canonical lifting}~\cite{WinterYang},
	\begin{equation}
		\widehat{\mathcal M}_K(\rho)
		=\sum_x K_x\rho K_x^\dagger\otimes |x\rangle\langle x|_X,
		\qquad
		\mathcal M(\rho)=\sum_x K_x\rho K_x^\dagger .
		\label{eq:record-channel}
	\end{equation}
	For a fixed channel $\mathcal M$, it was shown that $\inf_K Q(\widehat{\mathcal M}_K)=\EF^{\rm ch}(\mathcal M)$~\cite[Lemma~16]{WinterYang}, where the infimum is over finite Kraus lists. In computing each quantum capacity on the left, Alice and Bob can choose a code tailored to that lifting. We require a single code to work for every allowed pair $ (\mathcal M, K) $.
	
	Fix a common record alphabet of finite size
	$L_n\ge(\dim A\,\dim B)^{2n}$. Let $\mathfrak F_n(\mathcal N)$
	consist of all liftings in Eq.~\eqref{eq:record-channel} with
	$\mathcal M\in\mathfrak J_n(\mathcal N)$ and at most $L_n$
	outcomes, padding shorter lists with zeros. Alice and Bob use the same unknown lifting independently $\ell$ times. They may
	choose a new encoder and decoder for each $\ell$, but the
	entanglement fidelity must tend to one uniformly over the
	family as $\ell\to\infty$. The supremum of the achievable
	unassisted entanglement transmission rates, in qubits per use
	of the device, is the compound quantum capacity
	$Q_{\rm comp}(\mathfrak F_n(\mathcal N))$~\cite{BBNCompound}.
	
	\begin{corollary}[Quantum communication per port]\label{thm:record}
		For every finite-dimensional channel $\mathcal N$ and every $n\ge1$,
		\begin{equation}
			\EC^\parallel(\mathcal N)
			\le \frac{1}{n}Q_{\rm comp}(\mathfrak F_n(\mathcal N))
			=\frac{1}{n}B_n^{\rm ch}(\mathcal N)
			\le \frac{1}{n}\EF^{\rm ch}(\mathcal N^{\otimes n}).
			\label{eq:record-bounds}
		\end{equation}
		Theorem~\ref{thm:channel} is equivalent to the identity
		\begin{equation}
			\lim_{n\to\infty}\frac{1}{n}Q_{\rm comp}(\mathfrak F_n(\mathcal N))
			=\EC^\parallel(\mathcal N)
			\label{eq:record-limit}
		\end{equation}
		for every finite-dimensional channel $\mathcal N$.
	\end{corollary}
	
	\begin{proof}
		Fix $n$ and abbreviate $\mathfrak J=\mathfrak J_n(\mathcal N)$
		and $\mathfrak F=\mathfrak F_n(\mathcal N)$. We first compute
		$Q_{\rm comp}(\mathfrak F)$ at this fixed $n$. The compound coding theorem gives~\cite[Theorem~1]{BBNCompound}
		\begin{equation}
			Q_{\rm comp}(\mathfrak F)
			=\lim_{\ell\to\infty}\frac1\ell\max_{\tau}
			\inf_{\mathcal T\in\mathfrak F} I_{\rm c}(\tau,\mathcal T^{\otimes\ell}).
			\label{eq:record-single}
		\end{equation}
		The maximization is outside the infimum since the input $\tau$
		must be chosen independently of the lifting. For
		$\mathcal T=\widehat{\mathcal M}_K$, the isometry $\sum_x K_x\otimes|x\rangle_X|x\rangle_Z$ gives
		the environment $Z$ a copy of Bob's record. The coherent
		information is therefore~\cite{WinterYang}
		\begin{equation}
			I_{\rm c}(\rho,\mathcal T)
			=S(B^nX)-S(Z)=S(B^n\mid X)_{\mathcal T(\rho)}.
			\label{eq:record-ic}
		\end{equation}
		Let $\rho_j$ be the marginal of $\tau$ on the $j$th use of
		the device and $\bar\rho=\ell^{-1}\sum_j\rho_j$. Then
		\begin{equation}
			I_{\rm c}(\tau,\mathcal T^{\otimes\ell})
			=S(B^{n\ell}\mid X^\ell)
			\overset{\mathrm{(i)}}{\le}\sum_{j=1}^\ell I_{\rm c}(\rho_j,\mathcal T)\overset{\mathrm{(ii)}}{\le}\ell I_{\rm c}(\bar\rho,\mathcal T)
			=I_{\rm c}(\bar\rho^{\otimes\ell},\mathcal T^{\otimes\ell}).
			\label{eq:record-single-letter}
		\end{equation}
		In (i) we used the chain rule and strong subadditivity to
		condition each output block only on its own record. In (ii)
		we used concavity of conditional entropy. The same product
		input $\bar\rho^{\otimes\ell}$ thus does at least as well as
		$\tau$ for every lifting. We may restrict the maximization
		in Eq.~\eqref{eq:record-single} to such inputs, giving
		\[
		Q_{\rm comp}(\mathfrak F)
		=\max_\rho\inf_{\mathcal M\in\mathfrak J}\min_K
		I_{\rm c}(\rho,\widehat{\mathcal M}_K).
		\]
		Now fix $\rho$ on $A^n$ and a purification $\psi^\rho_{RA^n}$
		with $R\simeq A^n$. The Kraus operators give a pure-state
		ensemble of $(\mathrm{id}_R\otimes\mathcal M)(\psi^\rho)$,
		and $S(B^n\mid X)$ is its average entanglement. Conversely,
		the Hughston--Jozsa--Wootters theorem~\cite{HJW} allows us to
		realize an optimal ensemble by measuring the environment.
		Hence, as in Ref.~\cite[Eq.~(53)]{BBCW},
		\begin{equation}
			\min_K I_{\rm c}(\rho,\widehat{\mathcal M}_K)
			=\EF\bigl((\mathrm{id}_R\otimes\mathcal M)(\psi^\rho)\bigr)
			=:g(\rho,\mathcal M).
			\label{eq:record-fixed}
		\end{equation}
		We can choose an optimal ensemble with at most
		$(\dim A\,\dim B)^{2n}$ members~\cite[Lemma~43]{BBCW}.
		To see why the same alphabet suffices
		even for a rank-deficient input, pad this ensemble with zeros.
		The isometry from the support of the environment state into
		the record space then extends to the whole minimal environment,
		whose dimension is at most $(\dim A\,\dim B)^n$. This gives a
		Kraus list for $\mathcal M$ on all inputs.
		
		It remains to interchange the optimizations over $\rho$ and
		$\mathcal M$. For fixed $\mathcal M$, $g$ is concave in $\rho$ as a
		pointwise minimum of the concave functions in
		Eq.~\eqref{eq:record-ic}. For fixed $\rho$, it is convex in
		$\mathcal M$ by convexity of $\EF$. Taking $\psi^\rho$ to be the
		canonical purification obtained by vectorizing $\sqrt{\rho}$
		shows that $g$ is jointly continuous. Both the input state
		space and $\mathfrak J$ are compact and convex. We can thus
		apply Sion's minimax theorem~\cite{Sion} to the underlying
		channels, even though the liftings need not form a convex set.
		We obtain
		\begin{equation}
			\begin{aligned}
				Q_{\rm comp}(\mathfrak F)
				&=\max_\rho\min_{\mathcal M\in\mathfrak J}g(\rho,\mathcal M)
				=\min_{\mathcal M\in\mathfrak J}\max_\rho g(\rho,\mathcal M)\\
				&=\min_{\mathcal M\in\mathfrak J}\EF^{\rm ch}(\mathcal M)
				=B_n^{\rm ch}(\mathcal N),
			\end{aligned}
			\label{eq:record-minimax}
		\end{equation}
		where the second line uses Eqs.~\eqref{eq:bbcwch}
		and~\eqref{eq:channel-broadcast-def}.
		
		The two inequalities in Eq.~\eqref{eq:record-bounds} now
		follow from Eq.~\eqref{eq:channel-broadcast-bounds}. We have
		taken the coding limit $\ell\to\infty$ at fixed $n$. Dividing
		Eq.~\eqref{eq:record-minimax} by $n$ and letting $n\to\infty$
		identifies Eq.~\eqref{eq:record-limit} with the broadcast
		identity~\eqref{eq:channel-broadcast}. By
		Corollary~\ref{cor:broadcast}, its validity for all channels
		is equivalent to Theorem~\ref{thm:channel}.
	\end{proof}
	
	\emph{Prescribing only the mean marginal channel.}
	The rate is unchanged if we require only that
	\begin{equation}
		\Tr_{B_{\ne i}}\circ\mathcal M
		=\mathcal N_i\circ\Tr_{A_{\ne i}},\qquad
		\frac1n\sum_{i=1}^n\mathcal N_i=\mathcal N .
		\label{eq:record-mean-channel}
	\end{equation}
	The identity $Q_{\rm comp}(\mathfrak F)=\min_{\mathcal M\in\mathfrak J}
	\EF^{\rm ch}(\mathcal M)$ in Eq.~\eqref{eq:record-minimax}
	holds for any nonempty compact convex family $\mathfrak J$
	and its liftings with the same alphabet. The enlarged
	family has these properties by projection from the feasible
	tuples $(\mathcal M,\mathcal N_1,\ldots,\mathcal N_n)$.
	As in Sec.~\ref{sec:broadcast}, a uniform random permutation of
	the inputs, undone on the outputs, gives every port the mean
	channel $\mathcal N$. This cannot increase
	$\EF^{\rm ch}=\max_\rho g(\rho,\cdot)$ by convexity and
	permutation invariance. Hence the two minima agree.
	
	\subsection{Classical communication and the regularized MSW correspondence}
	\label{sec:capacity}\label{sec:msw}
	
	In Sec.~\ref{sec:record} Bob received a quantum system and
	the outcome of a measurement on the environment. For classical
	communication over $\mathcal N:A\to B$, Bob receives only $B$.
	Alice can generate her signal ensemble by measuring a reference
	system that purifies the input. For a fixed input state, both
	optimizations reduce to minimizing the average entropy of
	Bob's quantum output. What changes is which system we measure.
	
	Let $V:A\to BE$ be a Stinespring isometry for $\mathcal N$ and
	$\psi^\eta_{RA}$ a purification of the average input $\eta_A$.
	Write
	\begin{equation}
		\Omega^\eta_{RBE}
		=(I_R\otimes V)\psi^\eta_{RA}(I_R\otimes V^\dagger),
		\qquad \omega_\eta:=\Omega^\eta_{BE}=V\eta V^\dagger .
		\label{eq:common-dilation}
	\end{equation}
	Measuring $E$ prepares an ensemble on $RB$, as in
	Eq.~\eqref{eq:record-fixed}. Measuring $R$ prepares one on
	$BE$. Since the latter measurement commutes with $V$, Alice
	can perform it before the channel acts, obtaining a signal
	with label $Y$ and average state $\eta$. In each case, varying
	the measurement over finite rank-one POVMs realizes all
	finite pure-state decompositions of the unmeasured
	systems~\cite{HJW}. Thus~\cite{KoashiWinter,MSW,BBCW,WinterYang}
	\begin{align}
		\min_{\mathsf M:E\to X} S(B\mid X)&=\EF(\Omega^\eta_{RB}),
		\label{eq:measure-environment}\\
		\min_{\mathsf M:R\to Y} S(B\mid Y)&=\EF(\omega_\eta).
		\label{eq:measure-reference}
	\end{align}
	In the first line $S(B\mid X)$ is the coherent information of
	the lifting. In the second, $S(B)=S(\mathcal N(\eta))$ is
	fixed, so minimizing $S(B\mid Y)$ maximizes the Holevo
	information $I(Y{:}B)$. Pure signals suffice since refining
	a mixed signal into pure states cannot increase the average
	output entropy. This gives the Matsumoto--Shimono--Winter
	(MSW) correspondence~\cite[Theorem~1]{MSW},
	\begin{equation}
		\chi_{\mathcal N}(\eta)
		:=\max_{\{p_y,\psi_y\}:\,\sum_y p_y\psi_y=\eta} I(Y{:}B)
		=S(\mathcal N(\eta))-\EF(\omega_\eta).
		\label{eq:msw}
	\end{equation}
	If we prescribe the average $\eta^{\otimes n}$ for $n$ uses, the output entropy is additive. Dividing Eq.~\eqref{eq:msw}
	for the block by $n$ and using the regularization formula
	for $\EC$ gives the fixed-average identity~\cite[Eq.~(22)]{Huang},
	\begin{equation}
		\chi_{\mathcal N}^\infty(\eta)
		:=\lim_{n\to\infty}\frac1n
		\chi_{\mathcal N^{\otimes n}}(\eta^{\otimes n})
		=S(\mathcal N(\eta))-\EC(\omega_\eta).
		\label{eq:fixed-average}
	\end{equation}
	For the unassisted classical capacity, however, Alice may choose
	a different average on $A^n$ at each block length. The coding theorem of Holevo, Schumacher, and Westmoreland~\cite{HolevoBound,Holevo,SchumacherWestmoreland} gives
	\begin{equation}
		C(\mathcal N)=\lim_{n\to\infty}\frac1n
		\max_{\rho_{A^n}}\chi_{\mathcal N^{\otimes n}}(\rho_{A^n}).
		\label{eq:hsw}
	\end{equation}
	Can a correlated average improve the asymptotic rate? The following corollary establishes equality (also shown
	independently by Schmitt~\cite[Theorem~2.1]{Schmitt}). The restriction to a
	product concerns only the ensemble average. Individual signals
	may still be entangled across uses.
	
	\begin{corollary}[Regularized MSW correspondence]\label{cor:msw}
		For any finite-dimensional channel $\mathcal N$,
		\begin{equation}
			C(\mathcal N)
			=\max_{\eta_A}\lim_{n\to\infty}\frac1n
			\chi_{\mathcal N^{\otimes n}}(\eta_A^{\otimes n})
			=\max_{\eta_A}\bigl\{S(\mathcal N(\eta_A))-\EC(V\eta_A V^\dagger)\bigr\}.
			\label{eq:capacity}
		\end{equation}
	\end{corollary}
	
	\begin{proof}
		Fix $n$ and let $\rho_{A^n}$ be the average of an arbitrary
		signal ensemble. We will bound its Holevo information
		in terms of the mean of its one-use marginals. Put
		\[
		\bar\rho=\frac1n\sum_{i=1}^n\rho_{A_i},\qquad
		\tau=V^{\otimes n}\rho_{A^n}(V^\dagger)^{\otimes n},\qquad
		\beta=\Tr_{E^n}\tau .
		\]
		By linearity, the mean marginals of $\tau$ and $\beta$ are
		$\omega_{\bar\rho}$ and $\mathcal N(\bar\rho)$, respectively.
		Thus Eq.~\eqref{eq:mean} gives $\EF(\tau)\ge n\EC(\omega_{\bar\rho})$.
		To bound the output entropy, note that the support of
		$\mathcal N(\bar\rho)$ contains the support of each $\beta_{B_i}$.
		Hence $\supp\beta\subseteq\supp(\mathcal N(\bar\rho)^{\otimes n})$
		and we can write
		\begin{equation}
			\begin{aligned}
				D\bigl(\beta\Vert\mathcal N(\bar\rho)^{\otimes n}\bigr)
				&=-S(\beta)-\sum_{i=1}^n\Tr\bigl[\beta_{B_i}\log\mathcal N(\bar\rho)\bigr]\\
				&=nS(\mathcal N(\bar\rho))-S(\beta).
			\end{aligned}
			\label{eq:msw-entropy}
		\end{equation}
		Applying Eq.~\eqref{eq:msw} to the entire block gives
		\begin{equation}
			\begin{aligned}
				\chi_{\mathcal N^{\otimes n}}(\rho_{A^n})
				&=S(\beta)-\EF(\tau)\\
				&\overset{\mathrm{(i)}}{\le} S(\beta)-n\EC(\omega_{\bar\rho})\\
				&\overset{\mathrm{(ii)}}{=} n\chi_{\mathcal N}^\infty(\bar\rho)
				-D\bigl(\beta\Vert\mathcal N(\bar\rho)^{\otimes n}\bigr).
			\end{aligned}
			\label{eq:msw-converse}
		\end{equation}
		In (i) we used the bound on $\EF(\tau)$, and in (ii) we used
		Eqs.~\eqref{eq:msw-entropy} and~\eqref{eq:fixed-average}.
		For any prescribed mean $\eta$, the product $\eta^{\otimes n}$
		is feasible. Dropping the nonnegative relative entropy gives
		\begin{equation}
			\frac1n\chi_{\mathcal N^{\otimes n}}(\eta^{\otimes n})
			\le\frac1n\max_{\rho_{A^n}:\,\bar\rho=\eta}
			\chi_{\mathcal N^{\otimes n}}(\rho_{A^n})
			\le\chi_{\mathcal N}^\infty(\eta).
			\label{eq:partner-mean}
		\end{equation}
		Choose $\eta_*$ maximizing $\chi_{\mathcal N}^\infty$.
		Such a state exists by compactness and continuity of $S$ and
		$\EC$~\cite[Corollary~4]{Winter}. For every $n$, the unrestricted
		maximum in Eq.~\eqref{eq:hsw}, divided by $n$, lies between
		$n^{-1}\chi_{\mathcal N^{\otimes n}}(\eta_*^{\otimes n})$ and
		$\chi_{\mathcal N}^\infty(\eta_*)$. The lower bound converges
		to the upper bound by Eq.~\eqref{eq:fixed-average}, proving
		Eq.~\eqref{eq:capacity}.
	\end{proof}
	
	\subsection{Potential classical capacity}\label{sec:potential}
	
	Corollary~\ref{cor:msw} allows us to fix a product average across repeated uses of a channel. We next consider two different channels used in parallel. Suppose Alice and Bob already have access to $\mathcal M$. Coding separately, they can send an additional $C(\mathcal N)$ bits per use of
	$\mathcal N$. Winter and Yang~\cite[Definition~8]{WinterYang}
	asked how large this increase can be under joint coding.
	Optimizing over all finite-dimensional partners gives the
	\emph{potential classical capacity}
	\begin{equation}
		C_{\rm p}(\mathcal N)
		:=\sup_{\mathcal M}\bigl[C(\mathcal N\otimes\mathcal M)-C(\mathcal M)\bigr].
		\label{eq:potential-def}
	\end{equation}
	With $\chi(\mathcal N)=\max_\eta\chi_{\mathcal N}(\eta)$ and
	$\chi_{\rm p}$ defined by replacing $C$ with $\chi$ in
	Eq.~\eqref{eq:potential-def}, their hierarchy reads
	$\chi(\mathcal N)\le C(\mathcal N)\le C_{\rm p}(\mathcal N)
	\le\chi_{\rm p}(\mathcal N)$~\cite[Eq.~(15)]{WinterYang}.
	
	For a product average on the two channels the output entropies
	add. The corresponding term for entanglement depends on how
	much extra it costs to prepare one receiver--environment state
	alongside the other. This suggests defining the \emph{conditional entanglement cost} by
	\begin{equation}
		\EC^{\rm cond}(\rho)
		:=\inf_\sigma\bigl[\EC(\rho\otimes\sigma)-\EC(\sigma)\bigr],
		\label{eq:conditional-cost}
	\end{equation}
	where $\sigma$ ranges over all finite-dimensional bipartite states and the infimum can also be taken on correlated extensions. For $\rho_{BE}$ and $\sigma_{B'E'}$, the cost of the
	product is evaluated across $BB':EE'$.
	Discarding $\rho$ gives the lower bound and preparing the
	states separately gives the upper bound in
	$0\le\EC^{\rm cond}(\rho)\le\EC(\rho)$.
	
	\begin{theorem}[Potential classical capacity]\label{thm:potential}
		For a finite-dimensional channel $\mathcal N:A\to B$ with Stinespring isometry
		$V:A\to BE$ and $\omega_\eta=V\eta V^\dagger$,
		\begin{equation}
			C_{\rm p}(\mathcal N)
			=\max_{\eta_A}\bigl\{S(\mathcal N(\eta_A))
			-\EC^{\rm cond}(\omega_\eta)\bigr\}.
			\label{eq:potential}
		\end{equation}
	\end{theorem}
	For a fixed average input $\eta$, the output entropy is the same in all three optimizations. Equations~\eqref{eq:msw},
	\eqref{eq:capacity}, and~\eqref{eq:potential} give
	\[
	\begin{aligned}
		\chi(\mathcal N)
		&=\max_\eta\bigl\{S(\mathcal N(\eta))-\EF(\omega_\eta)\bigr\},\\
		C(\mathcal N)
		&=\max_\eta\bigl\{S(\mathcal N(\eta))-\EC(\omega_\eta)\bigr\},\\
		C_{\rm p}(\mathcal N)
		&=\max_\eta\bigl\{S(\mathcal N(\eta))-\EC^{\rm cond}(\omega_\eta)\bigr\}.
	\end{aligned}
	\]
	Each maximization is over a single input state. The
	regularization in the last two expressions is contained in
	the entanglement costs.

	To see why the optimization over partners requires some care,
	fix $\mathcal M:A'\to B'$ with Stinespring isometry
	$W:A'\to B'E'$ and write $\sigma_\xi=W\xi W^\dagger$.
	For a product average $\eta\otimes\xi$,
	Eq.~\eqref{eq:fixed-average} gives
	\begin{equation}
		\begin{aligned}
			&\chi_{\mathcal N\otimes\mathcal M}^\infty(\eta\otimes\xi)-C(\mathcal M)\\
			&\quad=S(\mathcal N(\eta))
			-\bigl[\EC(\omega_\eta\otimes\sigma_\xi)-\EC(\sigma_\xi)\bigr]
			-\bigl[C(\mathcal M)-\chi_{\mathcal M}^\infty(\xi)\bigr].
		\end{aligned}
		\label{eq:fixed-partner}
	\end{equation}
	Following Shor~\cite[Eqs.~(5)--(8) and Lemma~2]{Shor}, we
	choose a linear term that makes $\xi$ optimal when added to
	$\chi_{\mathcal M}^\infty$. The same term occurs in the joint
	objective at $\eta\otimes\xi$ and cancels in the difference. Holevo and Shirokov~\cite[Proposition~3]{HolevoShirokov} analyzed this extension
	for the constrained Holevo quantity. We need to control its
	effect on the regularized capacity, where the signal states
	may be entangled across uses.
	
	Let $H$ be a nonzero positive operator on $A'$, set
	$L=\|H\|_\infty$, and fix an integer $k>L$. Shor's extension
	$\mathcal M_{H,k}$ takes an additional $k$-bit label, dephased
	in a fixed basis. An independent coin selects one of two
	branches and Bob learns the choice. With probability $1-p$,
	where $p=L/k$, the channel discards the label and applies
	$\mathcal M$. With probability $p$ it measures
	$\{H/L,I-H/L\}$ on $A'$ and sends the label on success or
	an erasure symbol on failure. For input $\xi$, an independent
	uniform label contributes $pk\,\Tr[(H/L)\xi]=\Tr(H\xi)$ bits
	on average. This contribution stays fixed as $p$ tends to zero.
	
	The test also replaces a use of $\mathcal M$. The next lemma
	bounds the loss from discarding its output and the gain from
	revealing the test outcome. Both vanish as $k\to\infty$.
	
	\begin{lemma}[Shor's extension for regularized capacity]
		\label{lem:linear-reward}
		Let $\mathcal M_{H,k}$ be the extension defined above and
		$d=\dim B'$. For every channel $\mathcal N$,
		\begin{equation}
			-2p\log d
			\le C(\mathcal N\otimes\mathcal M_{H,k})
			-\max_{\rho_{AA'}}\bigl\{
			\chi_{\mathcal N\otimes\mathcal M}^\infty(\rho)+\Tr(H\rho_{A'})\bigr\}
			\le p .
			\label{eq:linear-reward}
		\end{equation}
	\end{lemma}
	
	\begin{proof}
		Fix $k$ and an ensemble with message $X$ for $n$ uses of
		$\mathcal N\otimes\mathcal M_{H,k}$. Let $J$ be the set of
		tested positions, $Z$ the test outcomes and transmitted labels,
		and $Q=B^n B'_{J^c}$ the remaining quantum output.
		Trace out the labels at the input and denote the average
		state by $\rho_{A^n A'^n}$. Put
		$\bar\rho=n^{-1}\sum_i\rho_{A_iA'_i}$. If $N_s$ counts the successes, linearity of expectation gives
		\[
		k\,\mathbb E N_s
		=kp\sum_{i=1}^n\Tr[(H/L)\rho_{A'_i}]
		=n\Tr(H\bar\rho_{A'}).
		\]
		Since $J$ is independent of $X$, the chain rule gives
		\[
		I(X{:}QZJ)=I(X{:}Q\mid J)+I(X{:}Z\mid QJ).
		\]
		For fixed $J$, ignoring $Z$ leaves the same $XQ$ state as
		sending the reduced ensemble through
		$(\mathcal N\otimes\mathcal M)^{\otimes n}$ and discarding
		$B'_J$. In particular, the labels need not be independent of
		the other inputs. Hence
		\[
		I(X{:}Q\mid J)
		\overset{\mathrm{(i)}}{\le}
		\chi_{(\mathcal N\otimes\mathcal M)^{\otimes n}}(\rho_{A^n A'^n})
		\overset{\mathrm{(ii)}}{\le}
		n\chi_{\mathcal N\otimes\mathcal M}^\infty(\bar\rho).
		\]
		In (i) we used data processing and the fact that refining
		mixed signals into pure states cannot decrease the Holevo
		information. In (ii) we used Eq.~\eqref{eq:msw-converse}.
		Since $Z$ is classical, $S(Z\mid XQJ)\ge0$. Recording the
		outcomes takes one bit per test and the transmitted labels
		take $k$ bits per success. Thus
		\[
		I(X{:}Z\mid QJ)\le S(Z\mid J)
		\le np+k\,\mathbb E N_s=np+n\Tr(H\bar\rho_{A'}).
		\]
		Adding the bounds, maximizing over ensembles, and applying
		Eq.~\eqref{eq:hsw} gives the upper bound in
		Eq.~\eqref{eq:linear-reward}.
		
		For the lower bound, fix $\rho_{AA'}$ and choose an ensemble
		with message $X$ attaining
		$\chi_{(\mathcal N\otimes\mathcal M)^{\otimes n}}(\rho^{\otimes n})$.
		Append independent uniform $k$-bit labels $U=(U_1,\ldots,U_n)$
		and use $(X,U)$ as the message. By the chain rule and data
		processing,
		\[
		I(XU{:}QZJ)\ge I(X{:}Q\mid J)+I(U{:}Z\mid XJ).
		\]
		For each fixed $J$, the loss from discarding $B'_J$ in the
		output of the original channel is
		$I(X{:}B'_J\mid Q)\le2|J|\log d$, since each conditional
		entropy of $B'_J$ has absolute value at most $|J|\log d$.
		Averaging over $J$ gives a loss of at most $2np\log d$. The success pattern is
		independent of $U$ given $X,J$, and each success reveals
		one full label. Hence $I(U{:}Z\mid XJ)=k\,\mathbb E N_s
		=n\Tr(H\rho_{A'})$. Combining these estimates yields
		\[
		I(XU{:}QZJ)\ge
		\chi_{(\mathcal N\otimes\mathcal M)^{\otimes n}}(\rho^{\otimes n})
		-2np\log d+n\Tr(H\rho_{A'}).
		\]
		Divide by $n$ and let $n\to\infty$ at fixed $k$.
		Equations~\eqref{eq:hsw} and~\eqref{eq:fixed-average} give the
		lower bound after maximizing over $\rho_{AA'}$.
	\end{proof}
	
	\begin{proof}[Proof of Theorem~\ref{thm:potential}]
		We first show that a product average suffices for any fixed
		partner $\mathcal M$. For $\rho_{AA'}$, let $\eta=\rho_A$,
		$\xi=\rho_{A'}$, $\tau=(V\otimes W)\rho(V\otimes W)^\dagger$
		and $\beta=\Tr_{EE'}\tau$. Replacing $\rho$ by $\eta\otimes\xi$
		increases the output entropy by $I(B{:}B')_\beta$ and replaces
		$\tau$ by the product of its marginals on $BE$ and $B'E'$. Hence
		\begin{equation}
			\chi_{\mathcal N\otimes\mathcal M}^\infty(\eta\otimes\xi)
			-\chi_{\mathcal N\otimes\mathcal M}^\infty(\rho)\overset{\mathrm{(i)}}{=}
			I(B{:}B')_\beta+\EC(\tau)-\EC(\omega_\eta\otimes\sigma_\xi)
			\overset{\mathrm{(ii)}}{\ge} I(B{:}B')_\beta.
			\label{eq:msw-replacement}
		\end{equation}
		In (i), we applied Eq.~\eqref{eq:fixed-average} to the two
		averages. In (ii) we used Theorem~\ref{thm:product} across
		$BB':EE'$. By Corollary~\ref{cor:msw}, maximizing the left-hand side of
		Eq.~\eqref{eq:fixed-partner} over $\eta,\xi$ therefore gives
		$C(\mathcal N\otimes\mathcal M)-C(\mathcal M)$. The first
		bracket on the right is at least $\EC^{\rm cond}(\omega_\eta)$ and the second is nonnegative. Taking the supremum over
		$\mathcal M$ gives
		\begin{equation}
			C_{\rm p}(\mathcal N)
			\le\sup_\eta\bigl\{S(\mathcal N(\eta))-\EC^{\rm cond}(\omega_\eta)\bigr\}.
			\label{eq:potential-upper}
		\end{equation}
		For the reverse inequality, fix $\eta$ and any auxiliary
		state $\sigma_{B'E'}$. Let $W$ map $A'$ isometrically onto
		$\supp\sigma$, and set
		\[
		\mathcal M(\cdot)=\Tr_{E'}[W(\cdot)W^\dagger],
		\qquad \xi=W^\dagger\sigma W .
		\]
		Then $\sigma_\xi=\sigma$ and $\xi$ has full rank. By Eq.~\eqref{eq:fixed-average}, concavity of entropy and convexity of
		$\EC$~\cite{DHR} imply concavity of $\chi_{\mathcal M}^\infty$. Since $\xi$ lies in the relative interior of the state space, there exists a Hermitian $G$ such that
		\[
		\chi_{\mathcal M}^\infty(\tau)
		\le\chi_{\mathcal M}^\infty(\xi)+\Tr[G(\tau-\xi)]
		\]
		for every state $\tau$ on $A'$. Taking $H=cI-G$ with
		$c>\|G\|_\infty$ makes $H$ positive and gives
		\begin{equation}
			\max_\tau\bigl\{\chi_{\mathcal M}^\infty(\tau)+\Tr(H\tau)\bigr\}
			=\chi_{\mathcal M}^\infty(\xi)+\Tr(H\xi).
			\label{eq:partner-optimal}
		\end{equation}
		To pass from this modified objective to the actual capacities,
		apply Lemma~\ref{lem:linear-reward} twice. Evaluate its lower
		bound at $\eta\otimes\xi$ and its upper bound with a trivial
		first channel, using Eq.~\eqref{eq:partner-optimal}. With
		$d=\dim B'$ and $p=\|H\|_\infty/k$ we obtain
		\begin{align*}
			C(\mathcal N\otimes\mathcal M_{H,k})
			&\ge \chi_{\mathcal N\otimes\mathcal M}^\infty(\eta\otimes\xi)
			+\Tr(H\xi)-2p\log d,\\
			C(\mathcal M_{H,k})
			&\le \chi_{\mathcal M}^\infty(\xi)+\Tr(H\xi)+p .
		\end{align*}
		Subtracting cancels the linear terms. By $\sigma_\xi=\sigma$
		and Eq.~\eqref{eq:fixed-average},
		\begin{equation}
			\begin{aligned}
				C_{\rm p}(\mathcal N)
				&\ge C(\mathcal N\otimes\mathcal M_{H,k})-C(\mathcal M_{H,k})\\
				&\ge S(\mathcal N(\eta))
				-\bigl[\EC(\omega_\eta\otimes\sigma)-\EC(\sigma)\bigr]
				-p(2\log d+1).
			\end{aligned}
			\label{eq:partner-cancellation}
		\end{equation}
		Let $k\to\infty$ at fixed $\eta$ and $\sigma$. The operator $H$
		and dimension $d$ are then fixed, so the error tends to zero.
		Taking the supremum first over $\sigma$ and then over $\eta$
		gives the reverse of Eq.~\eqref{eq:potential-upper}.
		
		It remains to show that the supremum over $\eta$ is attained.
		Because the dimension of $\sigma$ is unrestricted, we need a
		continuity bound independent of that dimension.
		For states $\rho,\rho'$ on
		$BE$, put $D=\min\{\dim B,\dim E\}$,
		$\epsilon=\tfrac12\|\rho-\rho'\|_1$ and
		$\delta=\sqrt{\epsilon(2-\epsilon)}$.
		Winter~\cite[proof of Corollary~4, after Eq.~(5)]{Winter}
		proved that for every bipartite $\zeta$,
		\[
		\bigl|\EF(\rho\otimes\zeta)-\EF(\rho'\otimes\zeta)\bigr|
		\le 2\delta\log D+(1+\delta)h_2\!\left(\frac{\delta}{1+\delta}\right).
		\]
		In $(\rho\otimes\sigma)^{\otimes n}$ replace one copy of $\rho$
		at a time, absorbing all other factors into $\zeta$. Dividing
		the resulting bound by $n$ and taking $n\to\infty$ gives the
		same modulus for $\EC(\rho\otimes\sigma)$ uniformly in $\sigma$.
		Subtracting $\EC(\sigma)$ and taking the infimum preserves the
		modulus. Thus $\EC^{\rm cond}$ is continuous, and compactness of
		the input state space gives the maximum in Eq.~\eqref{eq:potential}.
	\end{proof}
	
	\excludetoc
	\section*{Acknowledgements}
	L.L.\ acknowledges financial support from the European Union (ERC StG ETQO, Grant Agreement no.\ 101165230). 
	Y. L. is supported in part by the National Nature Science Foundation of China under Grant 62302346; in part by Hubei Provincial Nature Science Foundation of China under Grant 2024AFA045; and in part by the Fundamental Research Funds for the Central Universities under Grant 2042025kf0023. 
	X.W. is supported in part by the National Natural Science Foundation of China (Grant Nos.~92576114, 12447107) and in part by the Guangdong Provincial Quantum Science Strategic Initiative (Grant Nos.~GDZX2403008, GDZX2503001, and GDZX2403001).
	
	\bibliography{ref}

\end{document}